\pdfoutput=1
\documentclass[a4paper,USenglish]{lipics-v2021}
\hideLIPIcs
\nolinenumbers

\usepackage{graphicx}
\usepackage{amsmath}
\usepackage{amssymb}
\usepackage{booktabs}
\usepackage{algorithm}
\usepackage[noend]{algpseudocode}

\makeatletter
\newcommand{\longstate}[1]{\parbox[t]{\dimexpr\linewidth-\ALG@thistlm\relax}{\hangindent=\algorithmicindent\hangafter=1 #1\strut}}
\makeatother

\usepackage{tikz}

\theoremstyle{plain}
\newtheorem{problem}{Problem}

\newcommand{\ex}[1]{\textsf{#1}}
\newcommand{\linehead}[1]{\par\medskip\noindent\textbf{#1}\par\nobreak\smallskip\noindent\ignorespaces}

\AtBeginDocument{\hypersetup{pdfsubject={}}}

\usepackage{etoolbox}
\makeatletter
\patchcmd{\thebibliography}{\leftmargin8.5mm}{\settowidth\leftmargin{\@biblabel{#1}}\advance\leftmargin2mm}{}{\PackageError{main}{The bibliography of the class has changed}{}}
\makeatother
\title{The Smallest Ununfoldable Polyhedra Have Five Vertices and Five Faces}
\titlerunning{The Smallest Ununfoldable Polyhedra}

\author{Tonan Kamata}{Japan Advanced Institute of Science and Technology, Ishikawa, Japan}{kamata@jaist.ac.jp}{https://orcid.org/0009-0001-9786-9751}{}
\author{Takumi Shiota}{University of Hyogo, Hyogo, Japan}{takumi\_shiota@gsis.u-hyogo.ac.jp}{https://orcid.org/0009-0002-5181-324X}{}
\author{Ryuhei Uehara}{Japan Advanced Institute of Science and Technology, Ishikawa, Japan}{uehara@jaist.ac.jp}{https://orcid.org/0000-0003-0895-3765}{}

\authorrunning{T. Kamata, T. Shiota, and R. Uehara}

\Copyright{Tonan Kamata, Takumi Shiota, and Ryuhei Uehara}

\ccsdesc[500]{Theory of computation~Computational geometry}

\keywords{Polyhedron, Overlapping edge unfolding, Ununfoldable polyhedron}

\funding{This work was supported by JSPS KAKENHI Grant Numbers JP24H00690, JP25H00826 and JP25K24391, and by JST ACT-X Grant Number JPMJAX25C8.}

\acknowledgements{During the preparation of this paper, the authors used Claude Opus 5.6 and Claude Fable 5.2 (Anthropic) to write the programs, to run the computational experiments, to verify the results by exact computation, for 3D modeling, to draw the figures, to build the public repository, and to polish the text.
The authors reviewed and checked all of its output and take full responsibility for the content of this publication.}

\begin{document}

\maketitle

\begin{abstract}
An edge unfolding of a polyhedron, a flat polygon obtained by cutting it along its edges and flattening the faces onto the plane, may overlap.
Whether every convex polyhedron has a non-overlapping edge unfolding remained open for more than 500 years, until it was settled in the negative in November 2026.
On the other hand, non-convex polyhedra all of whose edge unfoldings overlap have long been known; such polyhedra are called ununfoldable, and ones with fewer vertices and faces have been sought.
Akitaya et al.\ conjectured that every polyhedron with fewer than 6 vertices or fewer than 6 faces has a non-overlapping edge unfolding.
In this paper, we refute this conjecture by finding an ununfoldable quadrangular pyramid with 5 vertices and 5 faces, and we show that it has the fewest vertices and, at the same time, the fewest faces among all ununfoldable polyhedra.
Moreover, for each of the cases where all the faces are convex, all are triangles, and all are acute triangles, we give an ununfoldable polyhedron with fewer vertices and fewer faces than the known examples.
\end{abstract}

\section{Introduction}
\label{sec:introduction}

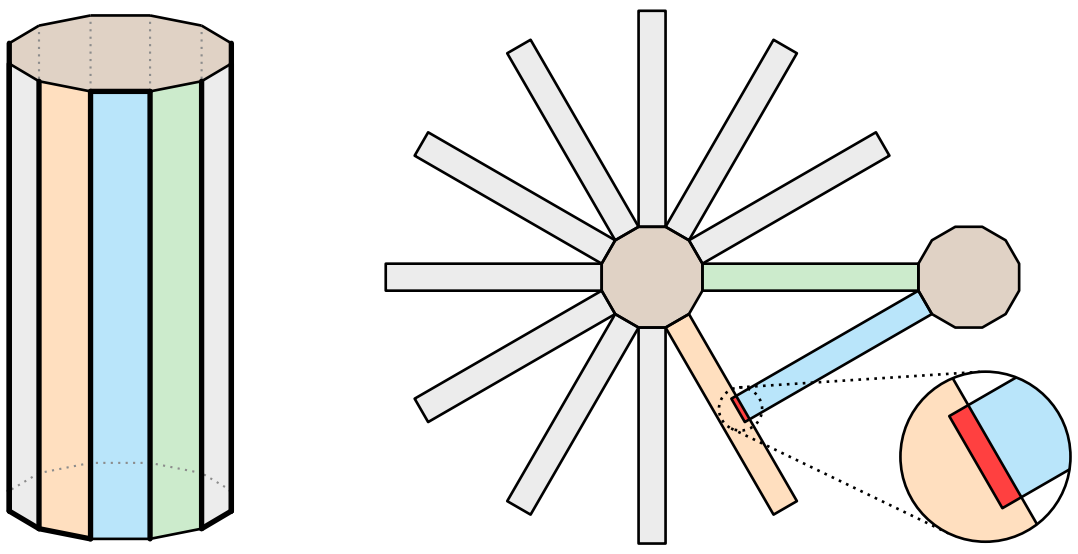
\begin{figure}[tb]
\centering
$\vcenter{\hbox{\begin{tikzpicture}[x=1pt,y=1pt,line width=0.5pt,line join=round]
\useasboundingbox (0,0) rectangle (42.40,99.09);
\fill[brown!60!gray!35] (26.80,84.50) -- (36.50,86.41) -- (42.10,89.73) -- (42.10,93.56) -- (36.50,96.88) -- (26.80,98.79) -- (15.60,98.79) -- (5.90,96.88) -- (0.30,93.56) -- (0.30,89.73) -- (5.90,86.41) -- (15.60,84.50) -- cycle;
\fill[cyan!25] (15.60,0.30) -- (26.80,0.30) -- (26.80,84.50) -- (15.60,84.50) -- cycle;
\fill[green!60!black!20] (26.80,0.30) -- (36.50,2.22) -- (36.50,86.41) -- (26.80,84.50) -- cycle;
\fill[gray!15] (36.50,2.22) -- (42.10,5.53) -- (42.10,89.73) -- (36.50,86.41) -- cycle;
\fill[gray!15] (42.10,5.53) -- (42.10,9.36) -- (42.10,93.56) -- (42.10,89.73) -- cycle;
\fill[gray!15] (0.30,9.36) -- (0.30,5.53) -- (0.30,89.73) -- (0.30,93.56) -- cycle;
\fill[gray!15] (0.30,5.53) -- (5.90,2.22) -- (5.90,86.41) -- (0.30,89.73) -- cycle;
\fill[orange!25] (5.90,2.22) -- (15.60,0.30) -- (15.60,84.50) -- (5.90,86.41) -- cycle;
\draw[densely dotted, black!45, line width=0.4pt] (42.10,9.36) -- (36.50,12.68);
\draw[densely dotted, black!45, line width=0.4pt] (36.50,12.68) -- (36.50,96.88);
\draw[densely dotted, black!45, line width=0.4pt] (36.50,12.68) -- (26.80,14.60);
\draw[densely dotted, black!45, line width=0.4pt] (26.80,14.60) -- (26.80,98.79);
\draw[densely dotted, black!45, line width=0.4pt] (26.80,14.60) -- (15.60,14.60);
\draw[densely dotted, black!45, line width=0.4pt] (15.60,14.60) -- (15.60,98.79);
\draw[densely dotted, black!45, line width=0.4pt] (15.60,14.60) -- (5.90,12.68);
\draw[densely dotted, black!45, line width=0.4pt] (5.90,12.68) -- (5.90,96.88);
\draw[densely dotted, black!45, line width=0.4pt] (5.90,12.68) -- (0.30,9.36);
\draw (15.60,0.30) -- (26.80,0.30);
\draw (26.80,84.50) -- (36.50,86.41);
\draw (26.80,0.30) -- (36.50,2.22);
\draw (36.50,86.41) -- (42.10,89.73);
\draw (42.10,89.73) -- (42.10,93.56);
\draw (42.10,93.56) -- (36.50,96.88);
\draw (36.50,96.88) -- (26.80,98.79);
\draw (26.80,98.79) -- (15.60,98.79);
\draw (15.60,98.79) -- (5.90,96.88);
\draw (5.90,96.88) -- (0.30,93.56);
\draw (0.30,93.56) -- (0.30,89.73);
\draw (0.30,89.73) -- (5.90,86.41);
\draw (5.90,86.41) -- (15.60,84.50);
\draw[line width=1.0pt, line cap=round] (15.60,84.50) -- (26.80,84.50);
\draw[line width=1.0pt, line cap=round] (26.80,0.30) -- (26.80,84.50);
\draw[line width=1.0pt, line cap=round] (36.50,2.22) -- (36.50,86.41);
\draw[line width=1.0pt, line cap=round] (36.50,2.22) -- (42.10,5.53);
\draw[line width=1.0pt, line cap=round] (42.10,5.53) -- (42.10,89.73);
\draw[line width=1.0pt, line cap=round] (42.10,5.53) -- (42.10,9.36);
\draw[line width=1.0pt, line cap=round] (42.10,9.36) -- (42.10,93.56);
\draw[line width=1.0pt, line cap=round] (0.30,9.36) -- (0.30,93.56);
\draw[line width=1.0pt, line cap=round] (0.30,9.36) -- (0.30,5.53);
\draw[line width=1.0pt, line cap=round] (0.30,5.53) -- (0.30,89.73);
\draw[line width=1.0pt, line cap=round] (0.30,5.53) -- (5.90,2.22);
\draw[line width=1.0pt, line cap=round] (5.90,2.22) -- (5.90,86.41);
\draw[line width=1.0pt, line cap=round] (5.90,2.22) -- (15.60,0.30);
\draw[line width=1.0pt, line cap=round] (15.60,0.30) -- (15.60,84.50);
\end{tikzpicture}%
}}$\hspace{10mm}%
$\vcenter{\hbox{\begin{tikzpicture}[x=1pt,y=1pt,line width=0.5pt,line join=round]
\useasboundingbox (0,0) rectangle (129.46,100.84);
\fill[green!60!black!20] (59.90,47.88) -- (59.90,52.96) -- (100.54,52.96) -- (100.54,47.88) -- cycle;
\fill[gray!15] (59.90,52.96) -- (57.36,57.36) -- (92.55,77.68) -- (95.09,73.28) -- cycle;
\fill[gray!15] (57.36,57.36) -- (52.96,59.90) -- (73.28,95.09) -- (77.68,92.55) -- cycle;
\fill[gray!15] (52.96,59.90) -- (47.88,59.90) -- (47.88,100.54) -- (52.96,100.54) -- cycle;
\fill[gray!15] (47.88,59.90) -- (43.48,57.36) -- (23.16,92.55) -- (27.56,95.09) -- cycle;
\fill[gray!15] (43.48,57.36) -- (40.94,52.96) -- (5.74,73.28) -- (8.28,77.68) -- cycle;
\fill[gray!15] (40.94,52.96) -- (40.94,47.88) -- (0.30,47.88) -- (0.30,52.96) -- cycle;
\fill[gray!15] (40.94,47.88) -- (43.48,43.48) -- (8.28,23.16) -- (5.74,27.56) -- cycle;
\fill[gray!15] (43.48,43.48) -- (47.88,40.94) -- (27.56,5.74) -- (23.16,8.28) -- cycle;
\fill[gray!15] (47.88,40.94) -- (52.96,40.94) -- (52.96,0.30) -- (47.88,0.30) -- cycle;
\fill[brown!60!gray!35] (59.90,52.96) -- (57.36,57.36) -- (52.96,59.90) -- (47.88,59.90) -- (43.48,57.36) -- (40.94,52.96) -- (40.94,47.88) -- (43.48,43.48) -- (47.88,40.94) -- (52.96,40.94) -- (57.36,43.48) -- (59.90,47.88) -- cycle;
\fill[brown!60!gray!35] (119.50,52.96) -- (116.96,57.36) -- (112.56,59.90) -- (107.48,59.90) -- (103.08,57.36) -- (100.54,52.96) -- (100.54,47.88) -- (103.08,43.48) -- (107.48,40.94) -- (112.56,40.94) -- (116.96,43.48) -- (119.50,47.88) -- cycle;
\fill[orange!25] (73.28,5.74) -- (77.68,8.28) -- (57.36,43.48) -- (52.96,40.94) -- cycle;
\fill[cyan!25] (65.34,27.56) -- (67.88,23.16) -- (103.08,43.48) -- (100.54,47.88) -- cycle;
\fill[red!75] (65.34,27.56) -- (67.88,23.16) -- (68.79,23.68) -- (66.25,28.08) -- cycle;
\draw (59.90,47.88) -- (59.90,52.96) -- (100.54,52.96) -- (100.54,47.88) -- cycle;
\draw (59.90,52.96) -- (57.36,57.36) -- (92.55,77.68) -- (95.09,73.28) -- cycle;
\draw (57.36,57.36) -- (52.96,59.90) -- (73.28,95.09) -- (77.68,92.55) -- cycle;
\draw (52.96,59.90) -- (47.88,59.90) -- (47.88,100.54) -- (52.96,100.54) -- cycle;
\draw (47.88,59.90) -- (43.48,57.36) -- (23.16,92.55) -- (27.56,95.09) -- cycle;
\draw (43.48,57.36) -- (40.94,52.96) -- (5.74,73.28) -- (8.28,77.68) -- cycle;
\draw (40.94,52.96) -- (40.94,47.88) -- (0.30,47.88) -- (0.30,52.96) -- cycle;
\draw (40.94,47.88) -- (43.48,43.48) -- (8.28,23.16) -- (5.74,27.56) -- cycle;
\draw (43.48,43.48) -- (47.88,40.94) -- (27.56,5.74) -- (23.16,8.28) -- cycle;
\draw (47.88,40.94) -- (52.96,40.94) -- (52.96,0.30) -- (47.88,0.30) -- cycle;
\draw (59.90,52.96) -- (57.36,57.36) -- (52.96,59.90) -- (47.88,59.90) -- (43.48,57.36) -- (40.94,52.96) -- (40.94,47.88) -- (43.48,43.48) -- (47.88,40.94) -- (52.96,40.94) -- (57.36,43.48) -- (59.90,47.88) -- cycle;
\draw (119.50,52.96) -- (116.96,57.36) -- (112.56,59.90) -- (107.48,59.90) -- (103.08,57.36) -- (100.54,52.96) -- (100.54,47.88) -- (103.08,43.48) -- (107.48,40.94) -- (112.56,40.94) -- (116.96,43.48) -- (119.50,47.88) -- cycle;
\draw (73.28,5.74) -- (77.68,8.28) -- (57.36,43.48) -- (52.96,40.94) -- cycle;
\draw (65.34,27.56) -- (67.88,23.16) -- (103.08,43.48) -- (100.54,47.88) -- cycle;
\draw[densely dotted] (66.80,29.68) -- (112.13,32.61);
\draw[densely dotted] (65.30,21.96) -- (106.20,2.23);
\draw[densely dotted] (67.07,25.62) circle[radius=4.06];
\begin{scope}
\clip (113.16,16.64) circle[radius=16.00];
\fill[white] (113.16,16.64) circle[radius=16.00];
\begin{scope}[shift={(113.16,16.64)},scale=3.9375,shift={(-67.07,-25.62)}]
\fill[green!60!black!20] (59.90,47.88) -- (59.90,52.96) -- (100.54,52.96) -- (100.54,47.88) -- cycle;
\fill[gray!15] (59.90,52.96) -- (57.36,57.36) -- (92.55,77.68) -- (95.09,73.28) -- cycle;
\fill[gray!15] (57.36,57.36) -- (52.96,59.90) -- (73.28,95.09) -- (77.68,92.55) -- cycle;
\fill[gray!15] (52.96,59.90) -- (47.88,59.90) -- (47.88,100.54) -- (52.96,100.54) -- cycle;
\fill[gray!15] (47.88,59.90) -- (43.48,57.36) -- (23.16,92.55) -- (27.56,95.09) -- cycle;
\fill[gray!15] (43.48,57.36) -- (40.94,52.96) -- (5.74,73.28) -- (8.28,77.68) -- cycle;
\fill[gray!15] (40.94,52.96) -- (40.94,47.88) -- (0.30,47.88) -- (0.30,52.96) -- cycle;
\fill[gray!15] (40.94,47.88) -- (43.48,43.48) -- (8.28,23.16) -- (5.74,27.56) -- cycle;
\fill[gray!15] (43.48,43.48) -- (47.88,40.94) -- (27.56,5.74) -- (23.16,8.28) -- cycle;
\fill[gray!15] (47.88,40.94) -- (52.96,40.94) -- (52.96,0.30) -- (47.88,0.30) -- cycle;
\fill[brown!60!gray!35] (59.90,52.96) -- (57.36,57.36) -- (52.96,59.90) -- (47.88,59.90) -- (43.48,57.36) -- (40.94,52.96) -- (40.94,47.88) -- (43.48,43.48) -- (47.88,40.94) -- (52.96,40.94) -- (57.36,43.48) -- (59.90,47.88) -- cycle;
\fill[brown!60!gray!35] (119.50,52.96) -- (116.96,57.36) -- (112.56,59.90) -- (107.48,59.90) -- (103.08,57.36) -- (100.54,52.96) -- (100.54,47.88) -- (103.08,43.48) -- (107.48,40.94) -- (112.56,40.94) -- (116.96,43.48) -- (119.50,47.88) -- cycle;
\fill[orange!25] (73.28,5.74) -- (77.68,8.28) -- (57.36,43.48) -- (52.96,40.94) -- cycle;
\fill[cyan!25] (65.34,27.56) -- (67.88,23.16) -- (103.08,43.48) -- (100.54,47.88) -- cycle;
\fill[red!75] (65.34,27.56) -- (67.88,23.16) -- (68.79,23.68) -- (66.25,28.08) -- cycle;
\draw (59.90,47.88) -- (59.90,52.96) -- (100.54,52.96) -- (100.54,47.88) -- cycle;
\draw (59.90,52.96) -- (57.36,57.36) -- (92.55,77.68) -- (95.09,73.28) -- cycle;
\draw (57.36,57.36) -- (52.96,59.90) -- (73.28,95.09) -- (77.68,92.55) -- cycle;
\draw (52.96,59.90) -- (47.88,59.90) -- (47.88,100.54) -- (52.96,100.54) -- cycle;
\draw (47.88,59.90) -- (43.48,57.36) -- (23.16,92.55) -- (27.56,95.09) -- cycle;
\draw (43.48,57.36) -- (40.94,52.96) -- (5.74,73.28) -- (8.28,77.68) -- cycle;
\draw (40.94,52.96) -- (40.94,47.88) -- (0.30,47.88) -- (0.30,52.96) -- cycle;
\draw (40.94,47.88) -- (43.48,43.48) -- (8.28,23.16) -- (5.74,27.56) -- cycle;
\draw (43.48,43.48) -- (47.88,40.94) -- (27.56,5.74) -- (23.16,8.28) -- cycle;
\draw (47.88,40.94) -- (52.96,40.94) -- (52.96,0.30) -- (47.88,0.30) -- cycle;
\draw (59.90,52.96) -- (57.36,57.36) -- (52.96,59.90) -- (47.88,59.90) -- (43.48,57.36) -- (40.94,52.96) -- (40.94,47.88) -- (43.48,43.48) -- (47.88,40.94) -- (52.96,40.94) -- (57.36,43.48) -- (59.90,47.88) -- cycle;
\draw (119.50,52.96) -- (116.96,57.36) -- (112.56,59.90) -- (107.48,59.90) -- (103.08,57.36) -- (100.54,52.96) -- (100.54,47.88) -- (103.08,43.48) -- (107.48,40.94) -- (112.56,40.94) -- (116.96,43.48) -- (119.50,47.88) -- cycle;
\draw (73.28,5.74) -- (77.68,8.28) -- (57.36,43.48) -- (52.96,40.94) -- cycle;
\draw (65.34,27.56) -- (67.88,23.16) -- (103.08,43.48) -- (100.54,47.88) -- cycle;
\end{scope}
\end{scope}
\draw (113.16,16.64) circle[radius=16.00];
\end{tikzpicture}%
}}$
\caption{A regular $12$-gonal prism (left) and one of its overlapping edge unfoldings (right)~\cite{Sch97}. The thick lines and the dotted lines on the left are the edges to be cut, and the overlap is shown in red. The circle shows the overlap enlarged.}
\label{fig:prism}
\end{figure}

An \emph{edge unfolding} of a polyhedron is a flat polygon obtained by cutting it along its edges and flattening the faces onto the plane.
The study of edge unfoldings is generally traced back to Albrecht D\"{u}rer's 1525 book ``Underweysung der Messung mit dem Zirckel und Richtscheyt''~\cite{Dur25,DO07}.
In every edge unfolding drawn in this book, no two distinct faces have intersecting interiors in the plane.
In contrast, depending on how a polyhedron is cut, the resulting edge unfolding may have two faces whose interiors intersect (see \figurename~\ref{fig:prism}).
We call such an edge unfolding an \emph{overlapping edge unfolding}.
The following problem, which asks whether every convex polyhedron has a non-overlapping edge unfolding, is known as D\"{u}rer's problem; it remained open for more than 500 years.

\begin{problem}[\cite{DO07}, Open Problem 21.1]
\label{prob:durer}
Does every convex polyhedron have a non-overlapping edge unfolding?
\end{problem}

In November 2026, Barish settled this problem in the negative by giving a convex polyhedron with 276 vertices and 548 faces all of whose edge unfoldings overlap~\cite{Bar26}.
Since then, Demaine, and Shiota and Kamata, have each given smaller such polyhedra; the smallest one known has 60 vertices and 66 faces~\cite{Dem26,SK26}.

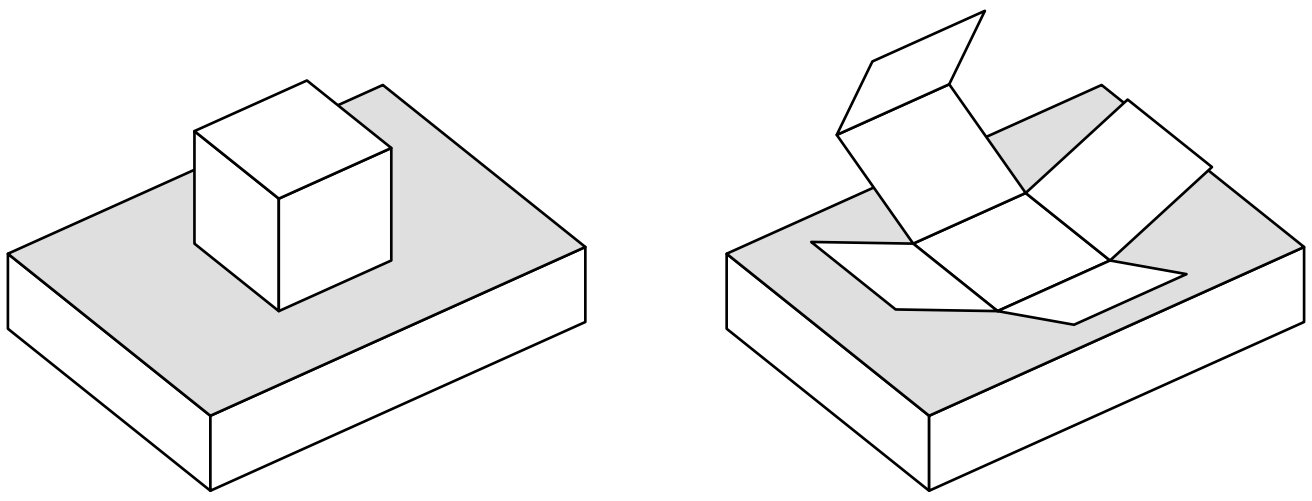
\begin{figure}[tb]
\centering
\begin{tikzpicture}[x={(0.8000cm,0.3600cm)}, y={(-0.6000cm,0.4800cm)}, z={(0cm,0.8000cm)},
                    scale=0.62, line join=round, line width=0.5pt]
  \filldraw[fill=white]   (0,0,0) -- (0,3.6,0) -- (0,3.6,1) -- (0,0,1) -- cycle;
  \filldraw[fill=white]   (0,0,0) -- (5,0,0) -- (5,0,1) -- (0,0,1) -- cycle;
  \filldraw[fill=gray!25] (0,0,1) -- (5,0,1) -- (5,3.6,1) -- (0,3.6,1) -- cycle;  %
  \filldraw[fill=white]   (1.7,1.05,1) -- (1.7,2.55,1) -- (1.7,2.55,2.5) -- (1.7,1.05,2.5) -- cycle;
  \filldraw[fill=white]   (1.7,1.05,1) -- (3.2,1.05,1) -- (3.2,1.05,2.5) -- (1.7,1.05,2.5) -- cycle;
  \filldraw[fill=white]   (1.7,1.05,2.5) -- (3.2,1.05,2.5) -- (3.2,2.55,2.5) -- (1.7,2.55,2.5) -- cycle;
\end{tikzpicture}\hspace{8mm}%
\begin{tikzpicture}[x={(0.8000cm,0.3600cm)}, y={(-0.6000cm,0.4800cm)}, z={(0cm,0.8000cm)},
                    scale=0.62, line join=round, line width=0.5pt]
  \filldraw[fill=white] (0,0,0) -- (0,3.6,0) -- (0,3.6,1) -- (0,0,1) -- cycle;
  \filldraw[fill=white] (0,0,0) -- (5,0,0) -- (5,0,1) -- (0,0,1) -- cycle;
  \fill[gray!25, even odd rule] (0,0,1) -- (5,0,1) -- (5,3.6,1) -- (0,3.6,1) -- cycle
    (1.7,1.05,1) -- (3.2,1.05,1) -- (3.2,2.55,1) -- (1.7,2.55,1) -- cycle;
  \draw (0,0,1) -- (5,0,1) -- (5,3.6,1) -- (0,3.6,1) -- cycle;
  \draw (1.7,1.05,1) -- (3.2,1.05,1) -- (3.2,2.55,1) -- (1.7,2.55,1) -- cycle;
  \filldraw[fill=white] (3.2,2.55,1) -- (1.7,2.55,1) -- (1.7,3.9095,1.6339) -- (3.2,3.9095,1.6339) -- cycle;  %
  \filldraw[fill=white] (3.2,1.05,1) -- (3.2,2.55,1) -- (4.5595,2.55,1.6339) -- (4.5595,1.05,1.6339) -- cycle;  %
  \filldraw[fill=white] (1.7,3.2755,2.9934) -- (3.2,3.2755,2.9934) -- (3.2,3.9095,1.6339) -- (1.7,3.9095,1.6339) -- cycle;  %
  \filldraw[fill=white] (1.7,2.55,1) -- (1.7,1.05,1) -- (0.3405,1.05,1.6339) -- (0.3405,2.55,1.6339) -- cycle;  %
  \filldraw[fill=white] (1.7,1.05,1) -- (3.2,1.05,1) -- (3.2,-0.3095,1.6339) -- (1.7,-0.3095,1.6339) -- cycle;  %
\end{tikzpicture}
\caption{One of the polyhedra given by Biedl et al.~\cite{BDD+98}, all of whose edge unfoldings overlap (left), and the same polyhedron partly unfolded (right). The gray face has a hole.}
\label{fig:biedl}
\end{figure}

\begin{figure}[tb]
\centering
\begin{tikzpicture}[x={(-0.0395cm,-0.6163cm)}, y={(0.9612cm,-0.2386cm)}, z={(0.2731cm,0.7505cm)},
                    scale=0.6221, line join=round, line width=0.5pt]
  \filldraw[fill=white] (2.3973,2.3973,-2.3973) -- (0.818,0.818,-0.1109) -- (0.818,0.1109,-0.818) -- cycle;
  \filldraw[fill=white] (1.0607,1.0607,1.0607) -- (1.0607,-1.0607,-1.0607) -- (0.818,0.1109,-0.818) -- (0.818,0.818,-0.1109) -- cycle;
  \filldraw[fill=white] (1.0607,1.0607,1.0607) -- (-1.0607,-1.0607,1.0607) -- (0.1109,-0.818,0.818) -- (0.818,-0.1109,0.818) -- cycle;
  \filldraw[fill=white] (1.0607,-1.0607,-1.0607) -- (1.0607,1.0607,1.0607) -- (0.818,-0.1109,0.818) -- (0.818,-0.818,0.1109) -- cycle;
  \filldraw[fill=white] (-2.3973,2.3973,2.3973) -- (-0.818,0.1109,0.818) -- (-0.1109,0.818,0.818) -- cycle;
  \filldraw[fill=white] (-1.0607,-1.0607,1.0607) -- (1.0607,1.0607,1.0607) -- (-0.1109,0.818,0.818) -- (-0.818,0.1109,0.818) -- cycle;
  \filldraw[fill=white] (-2.3973,-2.3973,-2.3973) -- (-0.1109,-0.818,-0.818) -- (-0.818,-0.818,-0.1109) -- cycle;
  \filldraw[fill=white] (-1.0607,-1.0607,1.0607) -- (1.0607,-1.0607,-1.0607) -- (0.818,-0.818,0.1109) -- (0.1109,-0.818,0.818) -- cycle;
  \filldraw[fill=white] (2.3973,-2.3973,2.3973) -- (0.818,-0.1109,0.818) -- (0.1109,-0.818,0.818) -- cycle;
  \filldraw[fill=white] (2.3973,-2.3973,2.3973) -- (0.818,-0.818,0.1109) -- (0.818,-0.1109,0.818) -- cycle;
\end{tikzpicture}\hspace{8mm}%
\begin{tikzpicture}[x={(-0.8648cm,0.1035cm)}, y={(0.3893cm,-0.4798cm)}, z={(0.3171cm,0.8713cm)},
                    scale=0.6294, line join=round, line width=0.5pt]
  \filldraw[fill=white] (2.3973,2.3973,-2.3973) -- (0.818,0.818,-0.1109) -- (0.818,0.1109,-0.818) -- cycle;
  \filldraw[fill=white] (2.3973,2.3973,-2.3973) -- (0.1109,0.818,-0.818) -- (0.818,0.818,-0.1109) -- cycle;
  \filldraw[fill=white] (2.3973,-2.3973,2.3973) -- (0.818,-0.1109,0.818) -- (0.1109,-0.818,0.818) -- cycle;
  \filldraw[fill=white] (1.0607,1.0607,1.0607) -- (-1.0607,-1.0607,1.0607) -- (0.1109,-0.818,0.818) -- (0.818,-0.1109,0.818) -- cycle;
  \filldraw[fill=white] (2.3973,-2.3973,2.3973) -- (0.818,-0.818,0.1109) -- (0.818,-0.1109,0.818) -- cycle;
  \filldraw[fill=white] (1.0607,-1.0607,-1.0607) -- (1.0607,1.0607,1.0607) -- (0.818,-0.1109,0.818) -- (0.818,-0.818,0.1109) -- cycle;
  \filldraw[fill=white] (-2.3973,2.3973,2.3973) -- (-0.1109,0.818,0.818) -- (-0.818,0.818,0.1109) -- cycle;
  \filldraw[fill=white] (1.0607,1.0607,1.0607) -- (-1.0607,1.0607,-1.0607) -- (-0.818,0.818,0.1109) -- (-0.1109,0.818,0.818) -- cycle;
  \filldraw[fill=white] (-2.3973,2.3973,2.3973) -- (-0.818,0.1109,0.818) -- (-0.1109,0.818,0.818) -- cycle;
  \filldraw[fill=white] (-1.0607,-1.0607,1.0607) -- (1.0607,1.0607,1.0607) -- (-0.1109,0.818,0.818) -- (-0.818,0.1109,0.818) -- cycle;
  \filldraw[fill=white] (-2.3973,-2.3973,-2.3973) -- (-0.818,-0.1109,-0.818) -- (-0.1109,-0.818,-0.818) -- cycle;
  \filldraw[fill=white] (1.0607,1.0607,1.0607) -- (1.0607,-1.0607,-1.0607) -- (0.818,0.1109,-0.818) -- (0.818,0.818,-0.1109) -- cycle;
  \filldraw[fill=white] (-1.0607,1.0607,-1.0607) -- (1.0607,1.0607,1.0607) -- (0.818,0.818,-0.1109) -- (0.1109,0.818,-0.818) -- cycle;
\end{tikzpicture}
\caption{Two views of a polyhedron given by Bern et al.~\cite{BDE+03}, which is topologically convex and ununfoldable; it has 20 vertices and 24 faces.}
\label{fig:bern}
\end{figure}
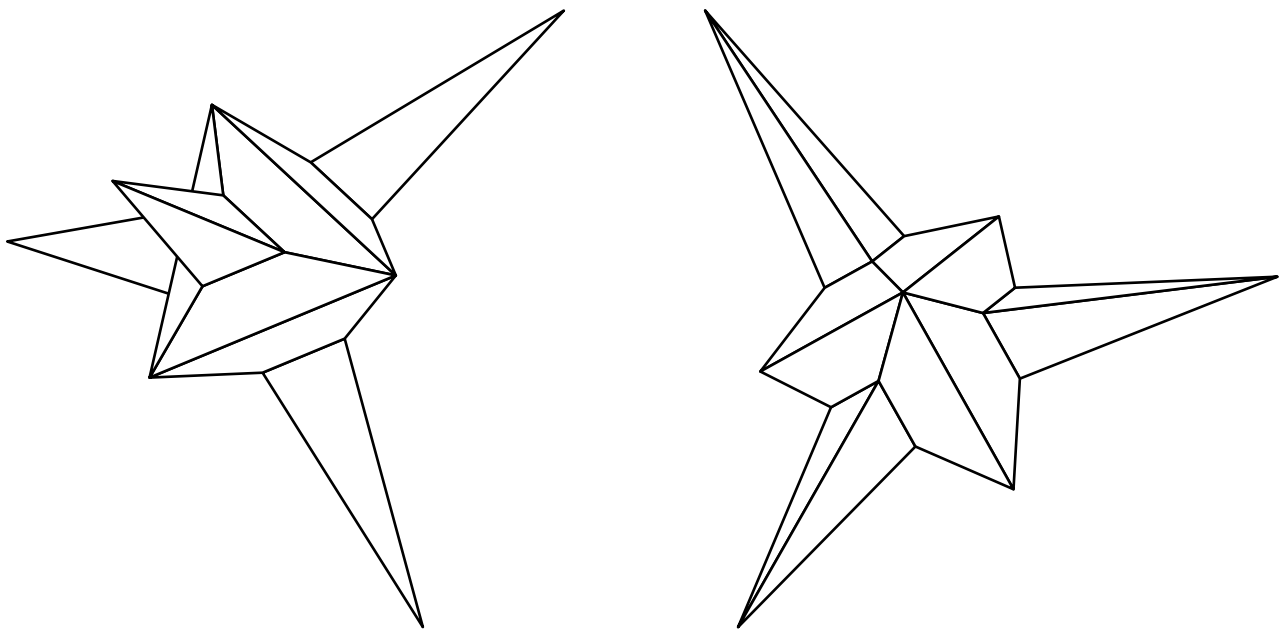

On the other hand, non-convex polyhedra all of whose edge unfoldings overlap have long been known.
For example, Biedl et al.\ gave polyhedra such as the one in \figurename~\ref{fig:biedl}~\cite{BDD+98}.
In this polyhedron, the gray face has a hole, and the faces of the upper box are joined to the lower box only along the edges on the rim of this hole.
Hence these faces overlap the gray face if they are opened outwards (\figurename~\ref{fig:biedl} right), and they do not fit in the hole if they are folded inwards.
However, Bern et al.\ stated that this polyhedron is not a satisfying example of a polyhedron all of whose edge unfoldings overlap, since it is not \emph{topologically convex} (it cannot be represented by a polyhedral graph, the graph of a convex polyhedron)~\cite{BDE+03}.
Bern et al.\ then constructed topologically convex polyhedra all of whose edge unfoldings overlap (see \figurename~\ref{fig:bern} for an example), and called such polyhedra \emph{edge-ununfoldable}.
Since we consider only edge unfoldings, we simply call them \emph{ununfoldable}.

Since the work of Bern et al., ununfoldable polyhedra with fewer vertices and faces have been sought (see \tablename~\ref{tab:records}).
In particular, focusing on the shape of the faces, examples have been given in which all the faces are convex, all are triangles, or all are acute triangles, as well as examples with a non-convex face.

\begin{table}[tb]
\caption{Ununfoldable polyhedra with few vertices and faces.}
\label{tab:records}
\centering
\begin{tabular}{@{}lrrl@{}}
\toprule
Shape of the faces & Vertices & Faces & Reference \\
\midrule
convex & 80 & 72 & Gr\"{u}nbaum~\cite{Gru01} \\
convex & 20 & 24 & Bern et al.~\cite{BDE+03} \\
convex & 13 & 13 & Gr\"{u}nbaum~\cite{Gru02} \\
convex & 8 & 9 & Lubiw and Lucier~\cite{LL05,Luc06} \\
convex & \textbf{7} & \textbf{8} & \textbf{this paper} \\
\midrule
triangles & 20 & 36 & Bern et al.~\cite{BDE+03} \\
triangles & 10 & 16 & Lubiw and Lucier~\cite{LL05,Luc06} \\
triangles & \textbf{7} & \textbf{10} & \textbf{this paper} \\
\midrule
acute triangles & 20 & 36 & Demaine et al.~\cite{DDE20} \\
acute triangles & \textbf{10} & \textbf{16} & \textbf{this paper} \\
\midrule
acute, stacked & 24 & 44 & Seamons~\cite{Sea26} \\
acute, stacked & \textbf{11} & \textbf{18} & \textbf{this paper} \\
\midrule
some non-convex & 7 & 6 & Akitaya et al.~\cite{ADE+22} \\
some non-convex & 6 & 7 & Akitaya et al.~\cite{ADE+22} \\
some non-convex & \textbf{5} & \textbf{5} & \textbf{this paper} \\
\bottomrule
\end{tabular}
\end{table}

\begin{figure}[tb]
\centering
\begin{tikzpicture}[scale=0.6, line cap=round, line width=0.5pt]
  \draw (-0.9330,1.7495) -- (-0.4330,-0.2165);
  \draw (-0.9330,1.7495) -- (0.4330,0.2165);
  \draw (-0.4330,-0.2165) -- (-2.2990,-3.0155);
  \draw (-0.4330,-0.2165) -- (0.4330,0.2165);
  \draw (-2.2990,-3.0155) -- (0.4330,-0.6495);
  \draw (-2.2990,-3.0155) -- (0.5000,-1.0359);
  \draw (0.4330,-0.6495) -- (4.1651,0.2165);
  \draw (0.4330,-0.6495) -- (0.5000,-1.0359);
  \draw (4.1651,0.2165) -- (0.4330,0.2165);
  \draw (4.1651,0.2165) -- (0.5000,-1.0359);
\end{tikzpicture}\hspace{8mm}%
\begin{tikzpicture}[scale=1.05, line cap=round, line width=0.5pt]
  \draw (-2.8925,-2.2158) -- (0.3447,-0.1859);
  \draw (-2.8925,-2.2158) -- (-1.2297,-0.9541);
  \draw (-2.8925,-2.2158) -- (-1.5417,-0.7858);
  \draw (0.3447,-0.1859) -- (-1.2297,-0.9541);
  \draw (-1.3179,-0.9065) -- (-0.3447,0.1859);
  \draw (-0.3447,0.1859) -- (-1.5417,-0.7858);
  \draw (-1.2297,-0.9541) -- (-1.5417,-0.7858);
\end{tikzpicture}
\caption{The two ununfoldable polyhedra given by Akitaya et al.~\cite{ADE+22}, one with 7 vertices and 6 faces (left) and the other with 6 vertices and 7 faces (right).}
\label{fig:akitaya}
\end{figure}
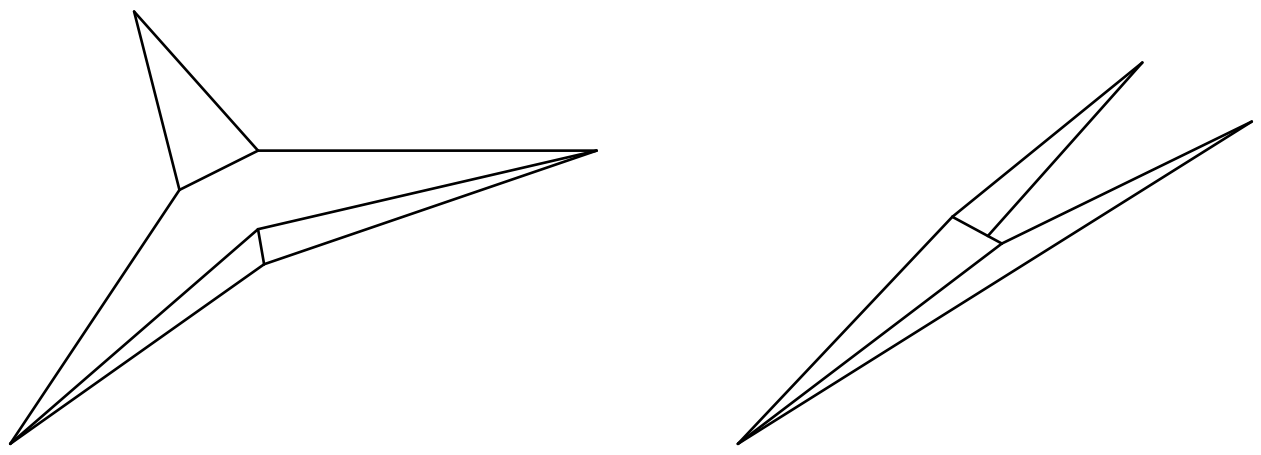

On the other hand, every convex polyhedron with at most 6 vertices is reported to have a non-overlapping edge unfolding~\cite{DiB90}.
Akitaya et al.\ considered the two polyhedra shown in \figurename~\ref{fig:akitaya} to be the smallest ununfoldable ones, and posed the following conjecture, which covers non-convex polyhedra as well.

\begin{conjecture}[\cite{ADE+22}, Conjecture 9]
\label{conj:ADE}
Every polyhedron with fewer than 6 vertices or fewer than 6 faces has a non-overlapping edge unfolding.
\end{conjecture}

\begin{figure}[tb]
\centering
\begin{tikzpicture}[scale=0.8768, baseline=(low), line cap=round, line width=0.5pt, inner sep=1.5pt]
  \coordinate (low) at (0,-2.6811);
  \fill[white] (-0.2681,-2.6811) -- (0.5000,-0.0604) -- (-0.5000,-0.9371) -- cycle;  %
  \fill[white] (0.4021,1.5277) -- (-0.3660,-0.0953) -- (0.5000,-0.0604) -- cycle;  %
  \fill[white] (1.9640,0.3209) -- (-3.0981,-0.0443) -- (-0.5000,-0.9371) -- cycle;  %
  \draw[densely dotted] (1.9640,0.3209) -- (0.5000,-0.0604);
  \draw[densely dotted] (-0.2681,-2.6811) -- (0.4021,1.5277);
  \draw[densely dotted] (0.3738,-0.4909) -- (0.5000,-0.0604);
  \draw[densely dotted] (-0.2444,0.1616) -- (-0.3660,-0.0953);
  \draw[densely dotted] (0.4831,0.2141) -- (0.5000,-0.0604);
  \draw[densely dotted] (-0.3660,-0.0953) -- (-3.0981,-0.0443);
  \draw[densely dotted] (-0.3660,-0.0953) -- (-0.5000,-0.9371);
  \draw[densely dotted] (-0.3660,-0.0953) -- (0.5000,-0.0604);
  \draw[densely dotted] (-0.5000,-0.9371) -- (0.5000,-0.0604);
  \draw (1.9640,0.3209) -- (-3.0981,-0.0443);
  \draw (1.9640,0.3209) -- (-0.5000,-0.9371);
  \draw (-0.2681,-2.6811) -- (-0.5000,-0.9371);
  \draw (-0.2681,-2.6811) -- (0.3738,-0.4909);
  \draw (0.4021,1.5277) -- (-0.2444,0.1616);
  \draw (0.4021,1.5277) -- (0.4831,0.2141);
  \draw (-3.0981,-0.0443) -- (-0.5000,-0.9371);
\end{tikzpicture}\hspace{8mm}%
\begin{tikzpicture}[scale=0.5307, baseline=(low), line cap=round, line width=0.5pt, inner sep=1.5pt]
  \coordinate (low) at (0,-3.6466);
  \fill[white] (2.2802,3.3068) -- (-3.1348,-0.3093) -- (-0.4383,-0.0012) -- cycle;  %
  \fill[white] (2.2802,3.3068) -- (-0.4383,-0.0012) -- (0.4383,-0.6679) -- cycle;  %
  \fill[white] (0.0442,1.3158) -- (-0.4383,-0.0012) -- (-0.4605,-0.9937) -- (-0.0664,-3.6466) -- cycle;  %
  \fill[white] (0.0442,1.3158) -- (-0.0664,-3.6466) -- (0.4383,-0.6679) -- cycle;  %
  \fill[white] (-0.4605,-0.9937) -- (-0.4383,-0.0012) -- (-3.1348,-0.3093) -- cycle;  %
  \draw[densely dotted] (0.1610,0.7281) -- (-0.4383,-0.0012);
  \draw[densely dotted] (-0.4605,-0.9937) -- (0.4383,-0.6679);
  \draw[densely dotted] (-0.4383,-0.0012) -- (0.4383,-0.6679);
  \draw (2.2802,3.3068) -- (-3.1348,-0.3093);
  \draw (2.2802,3.3068) -- (0.1610,0.7281);
  \draw (2.2802,3.3068) -- (0.4383,-0.6679);
  \draw (0.0442,1.3158) -- (-0.0664,-3.6466);
  \draw (0.0442,1.3158) -- (-0.4383,-0.0012);
  \draw (0.0442,1.3158) -- (0.4383,-0.6679);
  \draw (-0.0664,-3.6466) -- (-0.4605,-0.9937);
  \draw (-0.0664,-3.6466) -- (0.4383,-0.6679);
  \draw (-0.4605,-0.9937) -- (-3.1348,-0.3093);
  \draw (-0.4605,-0.9937) -- (-0.4383,-0.0012);
  \draw (-3.1348,-0.3093) -- (-0.4383,-0.0012);
\end{tikzpicture}
\caption{Two views of the polyhedron \ex{CF7}, all of whose faces are convex.}
\label{fig:CF7}
\end{figure}
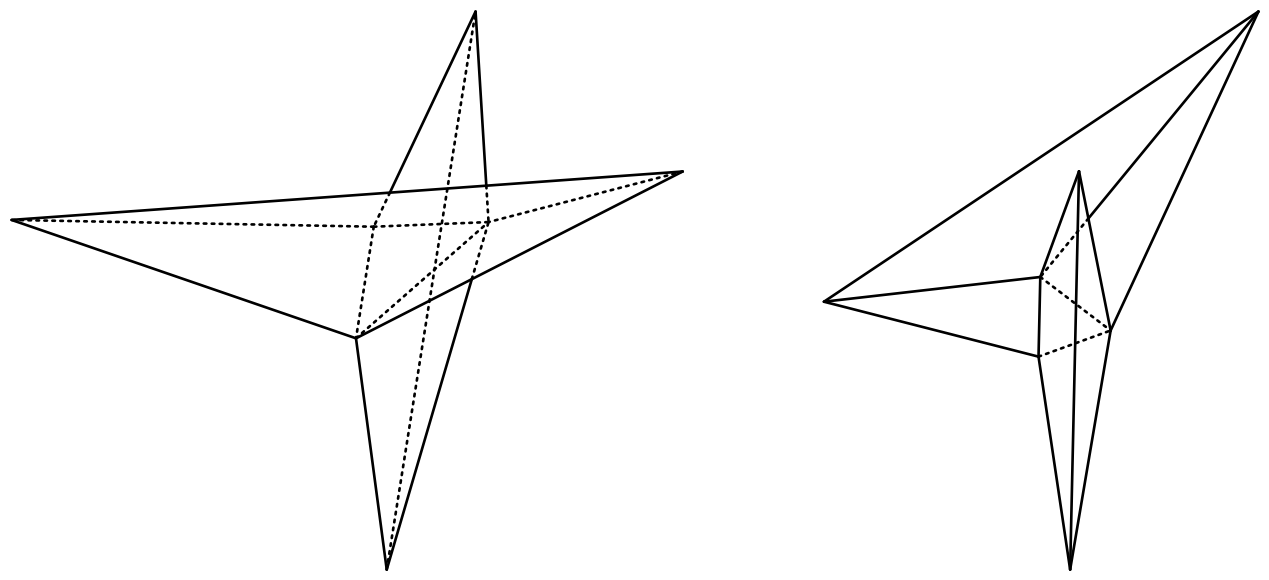

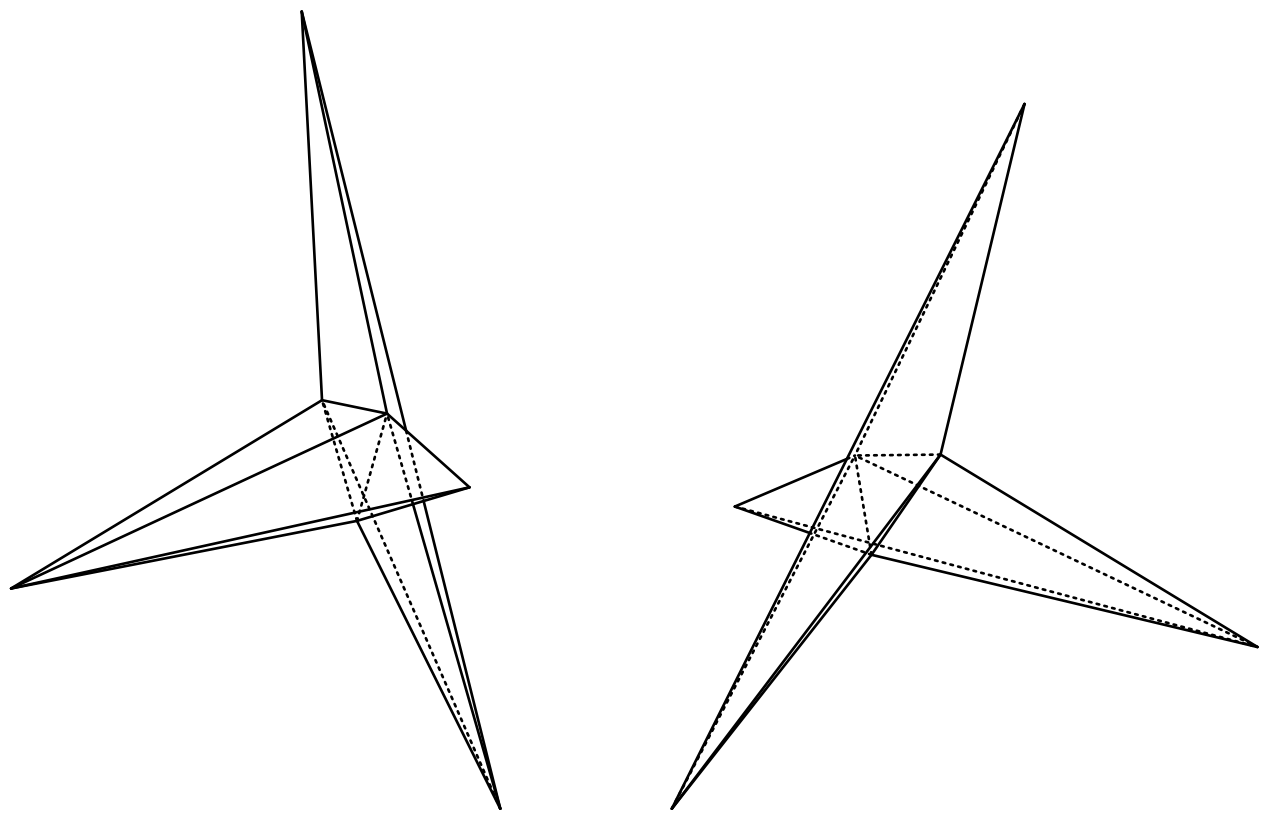
\begin{figure}[tb]
\centering
\begin{tikzpicture}[scale=0.4724, baseline=(low), line cap=round, line width=0.5pt, inner sep=1.5pt]
  \coordinate (low) at (0,-4.8739);
  \fill[white] (2.2509,-4.8739) -- (0.6653,0.6572) -- (0.2448,-0.8448) -- cycle;  %
  \fill[white] (-0.5291,6.2856) -- (0.6653,0.6572) -- (2.2509,-4.8739) -- cycle;  %
  \fill[white] (1.8201,-0.3751) -- (0.6653,0.6572) -- (-4.5983,-1.7911) -- cycle;  %
  \fill[white] (1.8201,-0.3751) -- (-4.5983,-1.7911) -- (0.2448,-0.8448) -- cycle;  %
  \fill[white] (-4.5983,-1.7911) -- (0.6653,0.6572) -- (-0.2448,0.8448) -- cycle;  %
  \fill[white] (-0.5291,6.2856) -- (-0.2448,0.8448) -- (0.6653,0.6572) -- cycle;  %
  \draw[densely dotted] (0.2448,-0.8448) -- (-0.2448,0.8448);
  \draw[densely dotted] (0.2448,-0.8448) -- (0.6653,0.6572);
  \draw[densely dotted] (0.9325,0.4183) -- (1.1779,-0.5666);
  \draw[densely dotted] (2.2509,-4.8739) -- (-0.2448,0.8448);
  \draw[densely dotted] (1.0289,-0.6110) -- (0.6653,0.6572);
  \draw (0.2448,-0.8448) -- (1.8201,-0.3751);
  \draw (0.2448,-0.8448) -- (-4.5983,-1.7911);
  \draw (0.2448,-0.8448) -- (2.2509,-4.8739);
  \draw (1.8201,-0.3751) -- (-4.5983,-1.7911);
  \draw (1.8201,-0.3751) -- (0.6653,0.6572);
  \draw (-4.5983,-1.7911) -- (-0.2448,0.8448);
  \draw (-4.5983,-1.7911) -- (0.6653,0.6572);
  \draw (-0.5291,6.2856) -- (0.9325,0.4183);
  \draw (1.1779,-0.5666) -- (2.2509,-4.8739);
  \draw (-0.5291,6.2856) -- (-0.2448,0.8448);
  \draw (-0.5291,6.2856) -- (0.6653,0.6572);
  \draw (2.2509,-4.8739) -- (1.0289,-0.6110);
  \draw (-0.2448,0.8448) -- (0.6653,0.6572);
\end{tikzpicture}\hspace{10mm}%
\begin{tikzpicture}[scale=0.4724, baseline=(low), line cap=round, line width=0.5pt, inner sep=1.5pt]
  \coordinate (low) at (0,-4.2559);
  \fill[white] (-0.4833,-0.7015) -- (-0.7150,0.6885) -- (-2.3965,-0.0261) -- cycle;  %
  \fill[white] (-3.2789,-4.2559) -- (0.4833,0.7015) -- (1.6593,5.6095) -- cycle;  %
  \fill[white] (-0.4833,-0.7015) -- (0.4833,0.7015) -- (-3.2789,-4.2559) -- cycle;  %
  \fill[white] (0.4833,0.7015) -- (-0.4833,-0.7015) -- (4.9208,-1.9925) -- cycle;  %
  \draw[densely dotted] (-0.4833,-0.7015) -- (-1.3471,-0.3966);
  \draw[densely dotted] (-0.4833,-0.7015) -- (-0.7150,0.6885);
  \draw[densely dotted] (-2.3965,-0.0261) -- (4.9208,-1.9925);
  \draw[densely dotted] (-0.8280,0.6404) -- (-0.7150,0.6885);
  \draw[densely dotted] (4.9208,-1.9925) -- (-0.7150,0.6885);
  \draw[densely dotted] (1.6593,5.6095) -- (-0.7150,0.6885);
  \draw[densely dotted] (-3.2789,-4.2559) -- (-0.7150,0.6885);
  \draw[densely dotted] (0.4833,0.7015) -- (-0.7150,0.6885);
  \draw (-1.3471,-0.3966) -- (-2.3965,-0.0261);
  \draw (-0.4833,-0.7015) -- (4.9208,-1.9925);
  \draw (-0.4833,-0.7015) -- (-3.2789,-4.2559);
  \draw (-0.4833,-0.7015) -- (0.4833,0.7015);
  \draw (-2.3965,-0.0261) -- (-0.8280,0.6404);
  \draw (4.9208,-1.9925) -- (0.4833,0.7015);
  \draw (1.6593,5.6095) -- (-3.2789,-4.2559);
  \draw (1.6593,5.6095) -- (0.4833,0.7015);
  \draw (-3.2789,-4.2559) -- (0.4833,0.7015);
\end{tikzpicture}
\caption{Two views of the polyhedron \ex{T7}, all of whose faces are triangles.}
\label{fig:T7}
\end{figure}

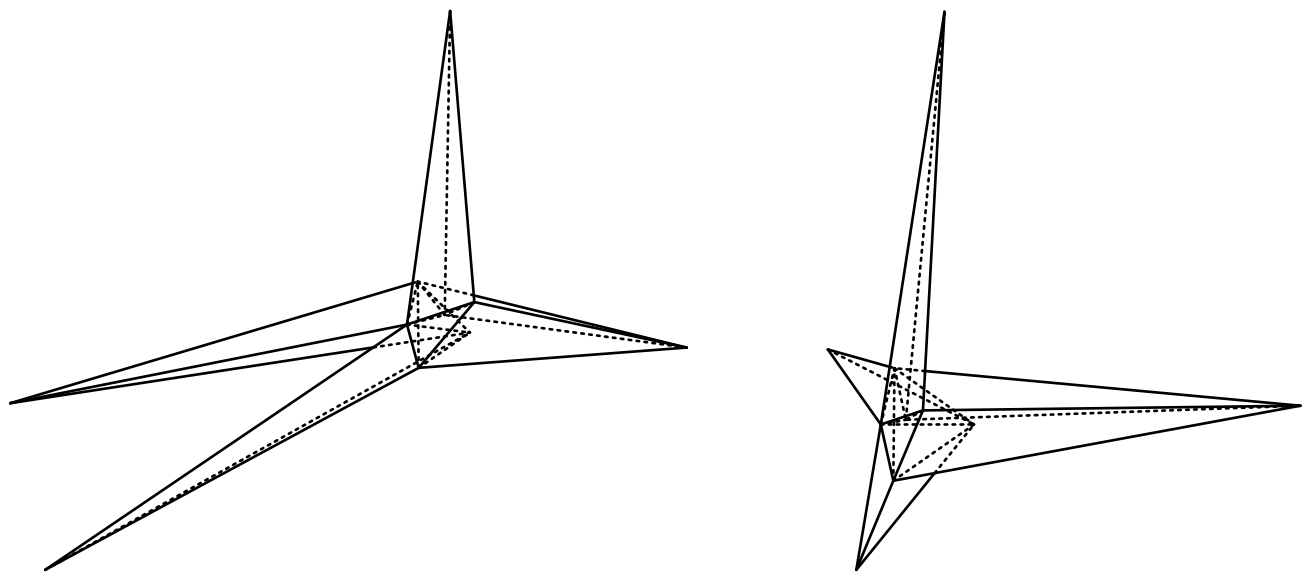
\begin{figure}[tb]
\centering
\begin{tikzpicture}[scale=0.0245, baseline=(low), line cap=round, line width=0.5pt, inner sep=1.5pt]
  \coordinate (low) at (0,-65.7925);
  \fill[white] (6.7645,0.3947) -- (-100.3175,-20.8292) -- (23.7490,-1.7711) -- cycle;  %
  \fill[white] (6.7645,0.3947) -- (-90.8619,-65.7925) -- (9.9173,-11.2922) -- cycle;  %
  \fill[white] (9.6754,11.9817) -- (-100.3175,-20.8292) -- (6.7645,0.3947) -- cycle;  %
  \fill[white] (23.7490,-1.7711) -- (9.6754,11.9817) -- (9.9173,-11.2922) -- cycle;  %
  \fill[white] (82.2257,-5.8172) -- (9.6754,11.9817) -- (16.9458,2.9879) -- cycle;  %
  \fill[white] (6.7645,0.3947) -- (16.9458,2.9879) -- (9.6754,11.9817) -- cycle;  %
  \fill[white] (6.7645,0.3947) -- (9.9173,-11.2922) -- (24.9446,6.4580) -- cycle;  %
  \fill[white] (6.7645,0.3947) -- (24.9446,6.4580) -- (18.4109,85.0113) -- cycle;  %
  \fill[white] (82.2257,-5.8172) -- (24.9446,6.4580) -- (9.9173,-11.2922) -- cycle;  %
  \draw[densely dotted] (24.7937,8.2727) -- (9.6754,11.9817);
  \draw[densely dotted] (82.2257,-5.8172) -- (16.9458,2.9879);
  \draw[densely dotted] (18.4109,85.0113) -- (16.9458,2.9879);
  \draw[densely dotted] (24.9446,6.4580) -- (16.9458,2.9879);
  \draw[densely dotted] (9.9173,-11.2922) -- (9.6754,11.9817);
  \draw[densely dotted] (9.9173,-11.2922) -- (23.7490,-1.7711);
  \draw[densely dotted] (-90.8619,-65.7925) -- (23.7490,-1.7711);
  \draw[densely dotted] (6.7645,0.3947) -- (9.6754,11.9817);
  \draw[densely dotted] (6.7645,0.3947) -- (23.7490,-1.7711);
  \draw[densely dotted] (6.7645,0.3947) -- (16.9458,2.9879);
  \draw[densely dotted] (8.3030,11.5723) -- (9.6754,11.9817);
  \draw[densely dotted] (-2.3417,-5.7789) -- (23.7490,-1.7711);
  \draw[densely dotted] (9.6754,11.9817) -- (23.7490,-1.7711);
  \draw[densely dotted] (9.6754,11.9817) -- (16.9458,2.9879);
  \draw (82.2257,-5.8172) -- (24.9446,6.4580);
  \draw (82.2257,-5.8172) -- (9.9173,-11.2922);
  \draw (82.2257,-5.8172) -- (24.7937,8.2727);
  \draw (18.4109,85.0113) -- (24.9446,6.4580);
  \draw (18.4109,85.0113) -- (6.7645,0.3947);
  \draw (24.9446,6.4580) -- (9.9173,-11.2922);
  \draw (24.9446,6.4580) -- (6.7645,0.3947);
  \draw (9.9173,-11.2922) -- (-90.8619,-65.7925);
  \draw (9.9173,-11.2922) -- (6.7645,0.3947);
  \draw (-90.8619,-65.7925) -- (6.7645,0.3947);
  \draw (6.7645,0.3947) -- (-100.3175,-20.8292);
  \draw (-100.3175,-20.8292) -- (8.3030,11.5723);
  \draw (-100.3175,-20.8292) -- (-2.3417,-5.7789);
\end{tikzpicture}\hspace{8mm}%
\begin{tikzpicture}[scale=0.0310, baseline=(low), line cap=round, line width=0.5pt, inner sep=1.5pt]
  \coordinate (low) at (0,-39.0000);
  \fill[white] (-12.5869,-8.0000) -- (-17.8099,-39.0000) -- (-9.9179,-20.0000) -- cycle;  %
  \fill[white] (-9.6760,4.0000) -- (-23.8790,8.0000) -- (-12.5869,-8.0000) -- cycle;  %
  \fill[white] (-9.9179,-20.0000) -- (-17.8099,-39.0000) -- (7.3002,-8.0000) -- cycle;  %
  \fill[white] (7.3002,-8.0000) -- (-9.6760,4.0000) -- (-9.9179,-20.0000) -- cycle;  %
  \fill[white] (76.9038,-4.0000) -- (-9.6760,4.0000) -- (-7.2435,-7.0000) -- cycle;  %
  \fill[white] (-12.5869,-8.0000) -- (-7.2435,-7.0000) -- (-9.6760,4.0000) -- cycle;  %
  \fill[white] (-12.5869,-8.0000) -- (-9.9179,-20.0000) -- (-3.5988,-5.0000) -- cycle;  %
  \fill[white] (-12.5869,-8.0000) -- (-3.5988,-5.0000) -- (0.9946,80.0000) -- cycle;  %
  \fill[white] (76.9038,-4.0000) -- (-3.5988,-5.0000) -- (-9.9179,-20.0000) -- cycle;  %
  \draw[densely dotted] (-3.1451,3.3965) -- (-9.6760,4.0000);
  \draw[densely dotted] (76.9038,-4.0000) -- (-7.2435,-7.0000);
  \draw[densely dotted] (0.9946,80.0000) -- (-7.2435,-7.0000);
  \draw[densely dotted] (-3.5988,-5.0000) -- (-7.2435,-7.0000);
  \draw[densely dotted] (-9.9179,-20.0000) -- (-9.6760,4.0000);
  \draw[densely dotted] (-9.9179,-20.0000) -- (7.3002,-8.0000);
  \draw[densely dotted] (-1.1042,-18.3758) -- (7.3002,-8.0000);
  \draw[densely dotted] (-12.5869,-8.0000) -- (-9.6760,4.0000);
  \draw[densely dotted] (-12.5869,-8.0000) -- (7.3002,-8.0000);
  \draw[densely dotted] (-12.5869,-8.0000) -- (-7.2435,-7.0000);
  \draw[densely dotted] (-10.6908,4.2858) -- (-9.6760,4.0000);
  \draw[densely dotted] (-23.8790,8.0000) -- (7.3002,-8.0000);
  \draw[densely dotted] (-9.6760,4.0000) -- (7.3002,-8.0000);
  \draw[densely dotted] (-9.6760,4.0000) -- (-7.2435,-7.0000);
  \draw (76.9038,-4.0000) -- (-3.5988,-5.0000);
  \draw (76.9038,-4.0000) -- (-9.9179,-20.0000);
  \draw (76.9038,-4.0000) -- (-3.1451,3.3965);
  \draw (0.9946,80.0000) -- (-3.5988,-5.0000);
  \draw (0.9946,80.0000) -- (-12.5869,-8.0000);
  \draw (-3.5988,-5.0000) -- (-9.9179,-20.0000);
  \draw (-3.5988,-5.0000) -- (-12.5869,-8.0000);
  \draw (-9.9179,-20.0000) -- (-17.8099,-39.0000);
  \draw (-9.9179,-20.0000) -- (-12.5869,-8.0000);
  \draw (-17.8099,-39.0000) -- (-12.5869,-8.0000);
  \draw (-17.8099,-39.0000) -- (-1.1042,-18.3758);
  \draw (-12.5869,-8.0000) -- (-23.8790,8.0000);
  \draw (-23.8790,8.0000) -- (-10.6908,4.2858);
\end{tikzpicture}
\caption{Two views of the polyhedron \ex{AT10}, all of whose faces are acute triangles.}
\label{fig:acute}
\end{figure}

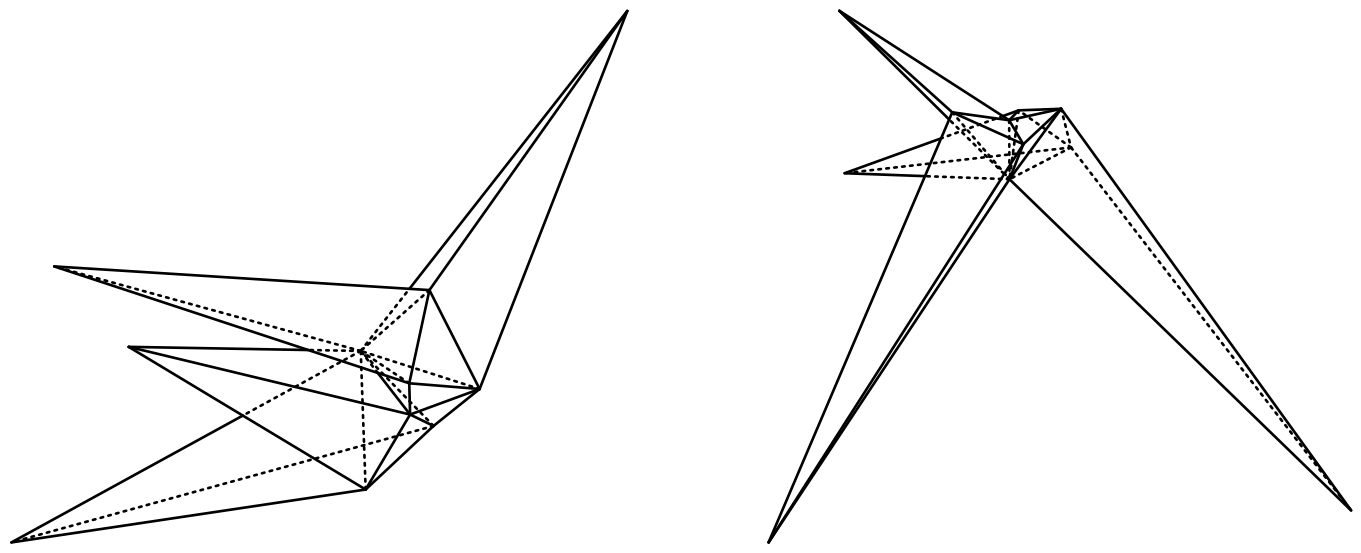
\begin{figure}[tb]
\centering
\begin{tikzpicture}[scale=0.1552, baseline=(low), line cap=round, line width=0.5pt, inner sep=1.5pt]
  \coordinate (low) at (0,-7.9509);
  \fill[white] (1.2102,-5.6970) -- (4.1029,-2.9878) -- (3.1036,-2.5016) -- cycle;  %
  \fill[white] (4.1029,-2.9878) -- (6.0666,-1.4136) -- (3.1036,-2.5016) -- cycle;  %
  \fill[white] (3.0684,-1.1702) -- (3.1036,-2.5016) -- (6.0666,-1.4136) -- cycle;  %
  \fill[white] (6.0666,-1.4136) -- (3.9273,2.8013) -- (3.0684,-1.1702) -- cycle;  %
  \fill[white] (3.1036,-2.5016) -- (3.0684,-1.1702) -- (0.9994,0.2082) -- cycle;  %
  \fill[white] (3.9273,2.8013) -- (6.0666,-1.4136) -- (12.3595,14.6934) -- cycle;  %
  \fill[white] (0.9994,0.2082) -- (3.9273,2.8013) -- (12.3595,14.6934) -- cycle;  %
  \fill[white] (1.2102,-5.6970) -- (0.9994,0.2082) -- (-13.8859,-7.9509) -- cycle;  %
  \fill[white] (1.2102,-5.6970) -- (3.1036,-2.5016) -- (-8.8890,0.3818) -- cycle;  %
  \fill[white] (3.1036,-2.5016) -- (0.9994,0.2082) -- (-8.8890,0.3818) -- cycle;  %
  \fill[white] (3.0684,-1.1702) -- (3.9273,2.8013) -- (-12.0629,3.8101) -- cycle;  %
  \draw[densely dotted] (6.0666,-1.4136) -- (0.9994,0.2082);
  \draw[densely dotted] (3.9273,2.8013) -- (0.9994,0.2082);
  \draw[densely dotted] (3.0684,-1.1702) -- (0.9994,0.2082);
  \draw[densely dotted] (1.2102,-5.6970) -- (0.9994,0.2082);
  \draw[densely dotted] (4.1029,-2.9878) -- (0.9994,0.2082);
  \draw[densely dotted] (4.1029,-2.9878) -- (-13.8859,-7.9509);
  \draw[densely dotted] (1.7268,-0.7286) -- (0.9994,0.2082);
  \draw[densely dotted] (0.9994,0.2082) -- (3.0752,2.8550);
  \draw[densely dotted] (0.9994,0.2082) -- (-12.0629,3.8101);
  \draw[densely dotted] (0.9994,0.2082) -- (-4.0251,-2.5459);
  \draw[densely dotted] (0.9994,0.2082) -- (-1.2388,0.2475);
  \draw (6.0666,-1.4136) -- (3.9273,2.8013);
  \draw (6.0666,-1.4136) -- (3.0684,-1.1702);
  \draw (6.0666,-1.4136) -- (4.1029,-2.9878);
  \draw (6.0666,-1.4136) -- (3.1036,-2.5016);
  \draw (6.0666,-1.4136) -- (12.3595,14.6934);
  \draw (3.9273,2.8013) -- (3.0684,-1.1702);
  \draw (3.9273,2.8013) -- (12.3595,14.6934);
  \draw (3.9273,2.8013) -- (-12.0629,3.8101);
  \draw (3.0684,-1.1702) -- (3.1036,-2.5016);
  \draw (3.0684,-1.1702) -- (-12.0629,3.8101);
  \draw (1.2102,-5.6970) -- (4.1029,-2.9878);
  \draw (1.2102,-5.6970) -- (3.1036,-2.5016);
  \draw (1.2102,-5.6970) -- (-13.8859,-7.9509);
  \draw (1.2102,-5.6970) -- (-8.8890,0.3818);
  \draw (4.1029,-2.9878) -- (3.1036,-2.5016);
  \draw (3.1036,-2.5016) -- (1.7268,-0.7286);
  \draw (3.1036,-2.5016) -- (-8.8890,0.3818);
  \draw (3.0752,2.8550) -- (12.3595,14.6934);
  \draw (-4.0251,-2.5459) -- (-13.8859,-7.9509);
  \draw (-1.2388,0.2475) -- (-8.8890,0.3818);
\end{tikzpicture}\hspace{8mm}%
\begin{tikzpicture}[scale=0.1129, baseline=(low), line cap=round, line width=0.5pt, inner sep=1.5pt]
  \coordinate (low) at (0,-20.2171);
  \fill[white] (3.8556,5.1819) -- (1.6384,3.1068) -- (0.8290,1.0563) -- cycle;  %
  \fill[white] (3.8556,5.1819) -- (0.8290,1.0563) -- (20.8433,-18.3435) -- cycle;  %
  \fill[white] (0.8290,1.0563) -- (1.3686,5.0912) -- (-8.8297,1.4091) -- cycle;  %
  \fill[white] (-2.5263,4.9759) -- (1.6384,3.1068) -- (0.8094,4.5132) -- cycle;  %
  \fill[white] (1.6384,3.1068) -- (3.8556,5.1819) -- (0.8094,4.5132) -- cycle;  %
  \fill[white] (1.3686,5.0912) -- (0.8094,4.5132) -- (3.8556,5.1819) -- cycle;  %
  \fill[white] (0.8290,1.0563) -- (-2.5263,4.9759) -- (-9.1388,10.9229) -- cycle;  %
  \fill[white] (1.6384,3.1068) -- (-2.5263,4.9759) -- (-13.2839,-20.2171) -- cycle;  %
  \fill[white] (0.8290,1.0563) -- (1.6384,3.1068) -- (-13.2839,-20.2171) -- cycle;  %
  \fill[white] (-2.5263,4.9759) -- (0.8094,4.5132) -- (-9.1388,10.9229) -- cycle;  %
  \draw[densely dotted] (3.8556,5.1819) -- (4.4345,2.9188);
  \draw[densely dotted] (4.4345,2.9188) -- (1.3686,5.0912);
  \draw[densely dotted] (4.4345,2.9188) -- (0.8290,1.0563);
  \draw[densely dotted] (4.4345,2.9188) -- (20.8433,-18.3435);
  \draw[densely dotted] (4.4345,2.9188) -- (-8.8297,1.4091);
  \draw[densely dotted] (1.3686,5.0912) -- (0.8290,1.0563);
  \draw[densely dotted] (0.4352,4.7542) -- (-3.1781,3.4497);
  \draw[densely dotted] (-2.5263,4.9759) -- (0.8290,1.0563);
  \draw[densely dotted] (0.8094,4.5132) -- (0.8290,1.0563);
  \draw[densely dotted] (0.8290,1.0563) -- (-4.1228,1.2372);
  \draw[densely dotted] (0.8290,1.0563) -- (-2.7059,4.5554);
  \draw (3.8556,5.1819) -- (1.3686,5.0912);
  \draw (3.8556,5.1819) -- (1.6384,3.1068);
  \draw (3.8556,5.1819) -- (0.8094,4.5132);
  \draw (3.8556,5.1819) -- (0.8290,1.0563);
  \draw (3.8556,5.1819) -- (20.8433,-18.3435);
  \draw (1.3686,5.0912) -- (0.8094,4.5132);
  \draw (1.3686,5.0912) -- (0.4352,4.7542);
  \draw (-3.1781,3.4497) -- (-8.8297,1.4091);
  \draw (-2.5263,4.9759) -- (1.6384,3.1068);
  \draw (-2.5263,4.9759) -- (0.8094,4.5132);
  \draw (-2.5263,4.9759) -- (-13.2839,-20.2171);
  \draw (-2.5263,4.9759) -- (-9.1388,10.9229);
  \draw (1.6384,3.1068) -- (0.8094,4.5132);
  \draw (1.6384,3.1068) -- (0.8290,1.0563);
  \draw (1.6384,3.1068) -- (-13.2839,-20.2171);
  \draw (0.8094,4.5132) -- (-9.1388,10.9229);
  \draw (0.8290,1.0563) -- (20.8433,-18.3435);
  \draw (-4.1228,1.2372) -- (-8.8297,1.4091);
  \draw (0.8290,1.0563) -- (-13.2839,-20.2171);
  \draw (-2.7059,4.5554) -- (-9.1388,10.9229);
\end{tikzpicture}
\caption{Two views of the polyhedron \ex{ATS11}, which is stacked and all of whose faces are acute triangles.}
\label{fig:ATS11}
\end{figure}

\noindent\textbf{Our contributions.} Herein, we refute Conjecture~\ref{conj:ADE} by giving an ununfoldable polyhedron with 5 vertices and 5 faces (see \figurename~\ref{fig:Q}).\footnote{The shapes of the polyhedra in the following figures are hard to convey on paper alone. The coordinates of each polyhedron and a rotating view of it are available at \url{https://doi.org/10.5281/zenodo.24837762}.}
Since it is a quadrangular pyramid, we call it \ex{Q}.
Moreover, we show that \ex{Q} has the fewest vertices and, at the same time, the fewest faces among all ununfoldable polyhedra.
We also give an ununfoldable polyhedron all of whose faces are convex (see \figurename~\ref{fig:CF7}); it has 7 vertices and 8 faces, fewer than the 8 vertices and 9 faces of the polyhedron of Lubiw and Lucier~\cite{LL05,Luc06}.
Similarly, we give an ununfoldable polyhedron all of whose faces are triangles (see \figurename~\ref{fig:T7}); it has 7 vertices and 10 faces, fewer than the 10 vertices and 16 faces of the polyhedron of Lubiw and Lucier~\cite{LL05,Luc06}.
In addition, we give an ununfoldable polyhedron all of whose faces are acute triangles (see \figurename~\ref{fig:acute}); it has 10 vertices and 16 faces, fewer than the 20 vertices and 36 faces of the polyhedron of Demaine et al.~\cite{DDE20}.
We further consider \emph{stacked} polyhedra, which are obtained by gluing tetrahedra together face to face (see Section~\ref{subsec:polyhedra} for the definition).
The polyhedron of Demaine et al.\ with 20 vertices and 36 faces is not stacked, and it was open whether there is an ununfoldable polyhedron that is stacked and all of whose faces are acute triangles~\cite{DDE20}.
In December 2026, Seamons gave such a polyhedron with 24 vertices and 44 faces~\cite{Sea26}.
We give one with fewer vertices and fewer faces, namely 11 vertices and 18 faces (see \figurename~\ref{fig:ATS11}).
We call these four polyhedra \ex{CF7}, \ex{T7}, \ex{AT10}, and \ex{ATS11}, respectively, after the shape of their faces (convex faces, triangles, and acute triangles), the property of being stacked, and their numbers of vertices.

\medskip
\noindent\textbf{Organization.} Section~\ref{sec:preliminaries} introduces the terminology and the existing methods used in this paper.
Section~\ref{sec:construction} describes how we found the five polyhedra.
In Section~\ref{sec:overlap}, we show that every edge unfolding of these polyhedra overlaps by combining the methods of Section~\ref{sec:preliminaries}.
Finally, Section~\ref{sec:conclusion} gives a summary and future work.

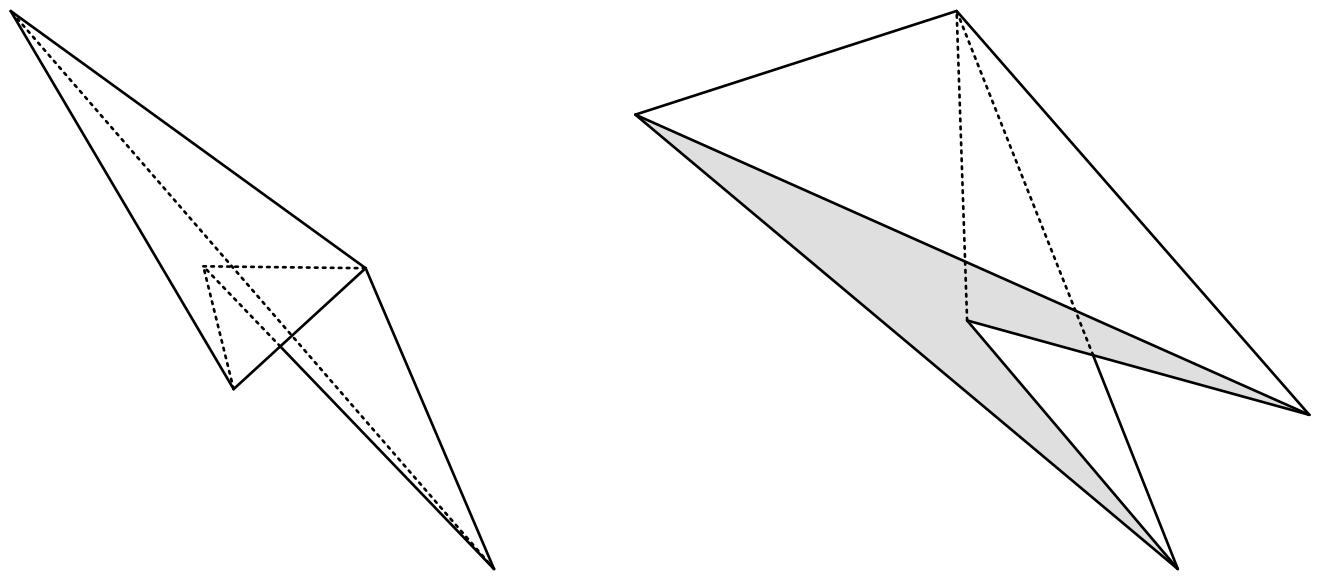
\begin{figure}[tb]
\centering
\begin{tikzpicture}[scale=0.9012, baseline=(low), line cap=round, line width=0.5pt, inner sep=1.5pt]
  \coordinate (low) at (0,-2.2213);
  \fill[white] (1.1912,-0.0140) -- (0.0000,0.0000) -- (2.1337,-2.2213) -- cycle;  %
  \fill[white] (1.1912,-0.0140) -- (-1.4138,1.8735) -- (0.2226,-0.9012) -- cycle;  %
  \draw[densely dotted] (2.1337,-2.2213) -- (-1.4138,1.8735);
  \draw[densely dotted] (0.5647,-0.5879) -- (0.0000,0.0000);
  \draw[densely dotted] (0.2226,-0.9012) -- (0.0000,0.0000);
  \draw[densely dotted] (0.0000,0.0000) -- (1.1912,-0.0140);
  \draw (2.1337,-2.2213) -- (0.5647,-0.5879);
  \draw (2.1337,-2.2213) -- (1.1912,-0.0140);
  \draw (-1.4138,1.8735) -- (0.2226,-0.9012);
  \draw (-1.4138,1.8735) -- (1.1912,-0.0140);
  \draw (0.2226,-0.9012) -- (1.1912,-0.0140);
\end{tikzpicture}\hspace{8mm}%
\begin{tikzpicture}[scale=2.7906, baseline=(low), line cap=round, line width=0.5pt, inner sep=1.5pt]
  \coordinate (low) at (0,-0.5890);
  \fill[white] (-0.0248,0.7334) -- (0.0000,0.0000) -- (0.4994,-0.5890) -- cycle;  %
  \fill[gray!25] (0.0000,0.0000) -- (0.8111,-0.2237) -- (-0.7863,0.4877) -- (0.4994,-0.5890) -- cycle;  %
  \fill[white] (-0.0248,0.7334) -- (-0.7863,0.4877) -- (0.8111,-0.2237) -- cycle;  %
  \draw[densely dotted] (0.2986,-0.0824) -- (-0.0248,0.7334);
  \draw[densely dotted] (0.0000,0.0000) -- (-0.0248,0.7334);
  \draw (0.4994,-0.5890) -- (-0.7863,0.4877);
  \draw (0.4994,-0.5890) -- (0.0000,0.0000);
  \draw (0.4994,-0.5890) -- (0.2986,-0.0824);
  \draw (-0.7863,0.4877) -- (0.8111,-0.2237);
  \draw (-0.7863,0.4877) -- (-0.0248,0.7334);
  \draw (0.8111,-0.2237) -- (0.0000,0.0000);
  \draw (0.8111,-0.2237) -- (-0.0248,0.7334);
\end{tikzpicture}
\caption{Two views of the quadrangular pyramid \ex{Q}. The base is colored gray, and hidden edges are dotted.}
\label{fig:Q}
\end{figure}

\section{Preliminaries}
\label{sec:preliminaries}

\subsection{Polyhedra and polyhedral graphs}
\label{subsec:polyhedra}

\begin{figure}[tb]
\centering
\input{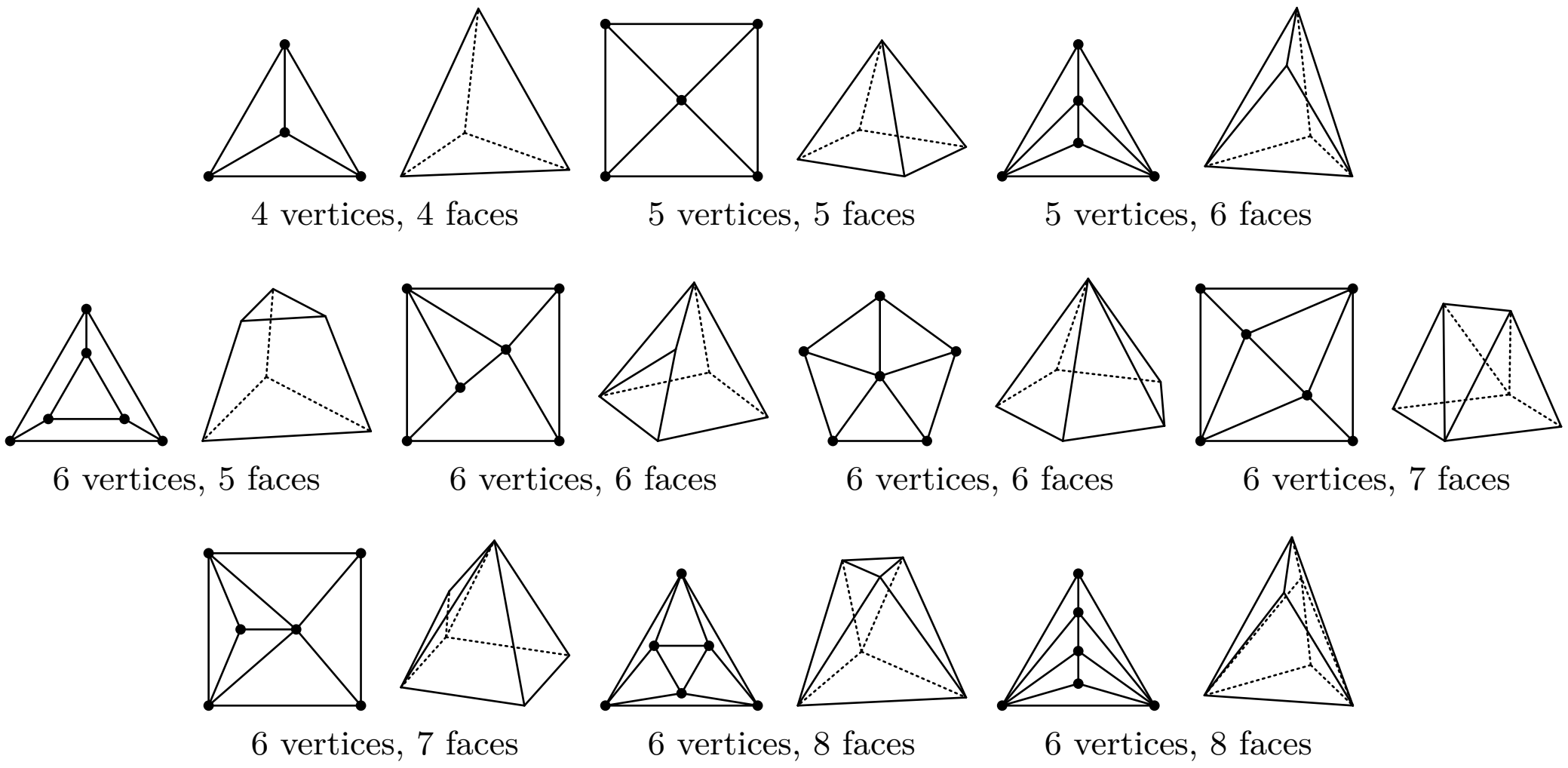}
\caption{All polyhedral graphs with 4 to 6 vertices (left of each pair) and an example of a convex polyhedron for each of them (right). There are $1$, $2$, and $7$ polyhedral graphs with 4, 5, and 6 vertices, respectively~\cite{OEIS26}. Each graph is drawn as the convex polyhedron on its right seen from directly above; its outer face corresponds to the base.}
\label{fig:graphs}
\end{figure}

A \emph{polyhedron} is a three-dimensional object consisting of at least four polygons, called \emph{faces}, joined at their edges.
A \emph{convex polyhedron} is a polyhedron in which the dihedral angle between any two adjacent faces is less than $\pi$.
A \emph{polyhedral graph} is the graph formed by the vertices and edges of a convex polyhedron.
The following theorem is known (see \figurename~\ref{fig:graphs} for examples).

\begin{theorem}[Steinitz's theorem~\cite{Ste22,Gru67,Zie95}]
\label{thm:steinitz}
A simple graph is a polyhedral graph if and only if it is $3$-connected and planar.
\end{theorem}

A polyhedron $P$ is \emph{topologically convex} if the graph formed by its vertices and edges is isomorphic to a polyhedral graph~\cite{BDE+03}.

\begin{figure}[tb]
\centering
\begin{tabular}{@{}c@{\hspace{14mm}}c@{}}
\begin{tikzpicture}[x=1pt, y=1pt, shift={(25.00,-0.00)}, baseline=0pt, line cap=round, line join=round, line width=0.5pt]
  \fill[white] (0.00,46.60) -- (-25.00,10.48) -- (0.00,0.00) -- cycle;
  \fill[gray!35] (0.00,0.00) -- (25.00,10.48) -- (0.00,46.60) -- cycle;
  \draw (0.00,0.00) -- (25.00,10.48);
  \draw (0.00,0.00) -- (-25.00,10.48);
  \draw (0.00,0.00) -- (0.00,46.60);
  \draw (25.00,10.48) -- (0.00,46.60);
  \draw (-25.00,10.48) -- (0.00,46.60);
  \fill[gray!35] (38.78,56.54) -- (63.78,20.42) -- (38.78,9.95) -- cycle;
  \draw[densely dotted] (63.78,20.42) -- (38.78,56.54);
  \draw (38.78,9.95) -- (63.78,20.42);
  \draw (38.78,9.95) -- (38.78,56.54);
  \draw (38.78,9.95) -- (80.45,37.52);
  \draw (63.78,20.42) -- (80.45,37.52);
  \draw (38.78,56.54) -- (80.45,37.52);
  \draw[-latex, line width=0.8pt] (36.78,24.39) -- (27.00,24.39);
\end{tikzpicture} & \begin{tikzpicture}[x=1pt, y=1pt, shift={(27.14,32.68)}, baseline=0pt, line cap=round, line join=round, line width=0.5pt]
  \fill[gray!35] (-15.51,4.16) -- (15.51,-4.16) -- (27.14,24.95) -- cycle;
  \fill[white] (-15.51,4.16) -- (-21.61,28.35) -- (-27.14,-24.95) -- cycle;
  \fill[gray!80] (21.61,-28.35) -- (15.51,-4.16) -- (-15.51,4.16) -- cycle;
  \fill[white] (-15.51,4.16) -- (27.14,24.95) -- (-21.61,28.35) -- cycle;
  \fill[white] (-15.51,4.16) -- (-27.14,-24.95) -- (21.61,-28.35) -- cycle;
  \draw (27.14,24.95) -- (-21.61,28.35);
  \draw (27.14,24.95) -- (-15.51,4.16);
  \draw (27.14,24.95) -- (15.51,-4.16);
  \draw (-21.61,28.35) -- (-27.14,-24.95);
  \draw (-21.61,28.35) -- (-15.51,4.16);
  \draw (-27.14,-24.95) -- (21.61,-28.35);
  \draw (-27.14,-24.95) -- (-15.51,4.16);
  \draw (21.61,-28.35) -- (-15.51,4.16);
  \draw (21.61,-28.35) -- (15.51,-4.16);
  \draw (-15.51,4.16) -- (15.51,-4.16);
  \fill[gray!35] (89.18,20.63) -- (77.56,-8.48) -- (46.53,-0.17) -- cycle;
  \fill[gray!80] (46.53,-0.17) -- (77.56,-8.48) -- (83.65,-32.68) -- cycle;
  \draw[densely dotted] (89.18,20.63) -- (77.56,-8.48);
  \draw[densely dotted] (83.65,-32.68) -- (77.56,-8.48);
  \draw[densely dotted] (46.53,-0.17) -- (77.56,-8.48);
  \draw (89.18,20.63) -- (83.65,-32.68);
  \draw (89.18,20.63) -- (46.53,-0.17);
  \draw (83.65,-32.68) -- (46.53,-0.17);
  \draw[-latex, line width=0.8pt] (44.53,-1.33) -- (29.14,-1.33);
\end{tikzpicture}\\
(a) & (b)
\end{tabular}
\caption{Gluing a tetrahedron (right) to a polyhedron (left). The faces to be glued are colored gray, and the hidden edges of the tetrahedron are dotted. (a) The two solids share only one face. (b) The two solids share two faces at once, so this is not the operation considered here.}
\label{fig:stacked}
\end{figure}
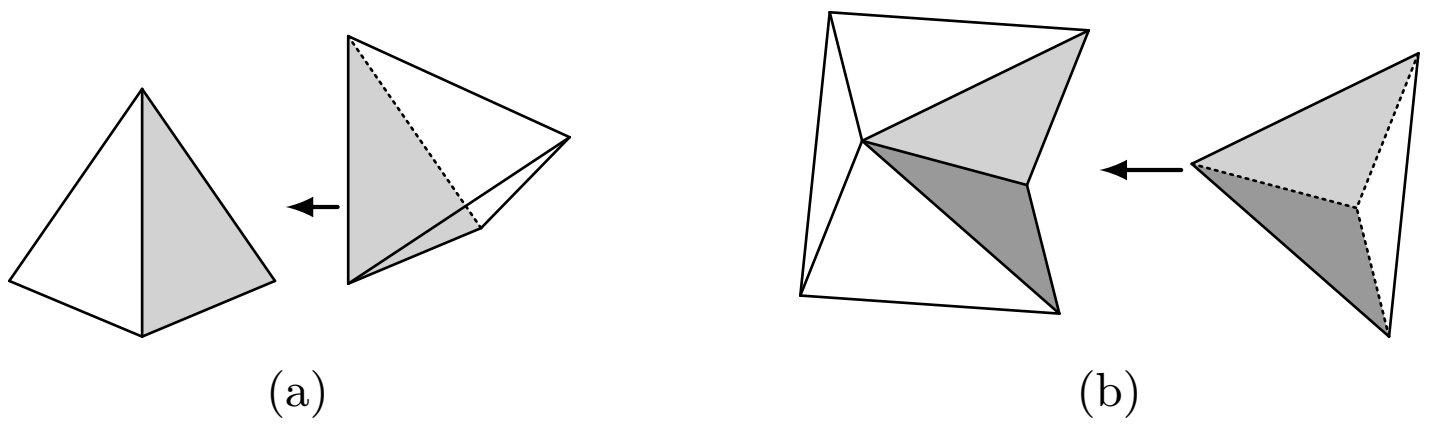

\emph{Stacked} polyhedra are a class of polyhedra all of whose faces are triangles~\cite{DDE20}.
They are the polyhedra obtained from a tetrahedron by repeatedly gluing a new tetrahedron onto exactly one face (see \figurename~\ref{fig:stacked}~(a)).
Each gluing adds one vertex of degree $3$, so a stacked polyhedron always has a vertex of degree $3$.
For example, the regular octahedron obtained in \figurename~\ref{fig:stacked}~(b) is not stacked, since every vertex of it has degree $4$.

\subsection{Overlap in edge unfoldings and rotational unfolding}
\label{subsec:rotational}

Two faces of a polyhedron $P$ are \emph{adjacent} if they share an edge.
The \emph{dual graph} $G_P$ of $P$ is the graph whose vertices are the faces of $P$ and whose edges join adjacent faces.
The following lemma is known for edge unfoldings and dual graphs.

\begin{lemma}[\cite{DO07}]
\label{lem:tree}
When $P$ is cut open along its edges, the edges of $G_P$ corresponding to the edges that are not cut form a spanning tree of $G_P$.
Thus the edge unfoldings of $P$ correspond one-to-one with the spanning trees of $G_P$.
\end{lemma}

For a spanning tree of $G_P$, the faces corresponding to a subtree form part of the resulting edge unfolding.
We call this set of faces a \emph{partial unfolding}.
It is determined by the subtree alone and appears in every edge unfolding whose spanning tree contains the subtree.
In particular, when the subtree is a path, we call it a \emph{path partial unfolding}.

Two distinct faces of an edge unfolding \emph{overlap} if their interiors intersect, and an edge unfolding \emph{overlaps} if two of its faces overlap~\cite{DO07,DO25}.
Shiota and Saitoh introduced \emph{rotational unfolding}, a method for deciding whether a polyhedron $P$ has an overlapping edge unfolding~\cite{SS24}.
It is based on the following lemma.

\begin{lemma}[\cite{Hir15,DDRW20}]
\label{lem:path}
Let $U$ be an edge unfolding of $P$ in which two faces $f$ and $g$ overlap.
Then $f$ and $g$ also overlap in the path partial unfolding for the path from $f$ to $g$ in the spanning tree of $G_P$ corresponding to $U$.
\end{lemma}

Based on this lemma, rotational unfolding consists of the following two steps.

\begin{description}
\item[Step 1.] Enumerate the paths in $G_P$ between every pair of vertices.
\item[Step 2.] For the path partial unfolding for each path, check whether its two end faces overlap.
\end{description}

If the check in Step~2 relies on floating-point arithmetic alone, rounding errors may lead to a wrong answer.
Herein, we instead use \emph{interval arithmetic}~\cite{Rum10}, as in the study of overlap in edge unfoldings of regular prisms~\cite{KKSU27}.
Interval arithmetic represents each number by an interval containing its true value.
For example, $\sqrt{2}$ is represented by an interval such as $[1.4142, 1.4143]$.
Every operation rounds the lower end of the resulting interval down and its upper end up, so the true value stays in the interval however many operations are performed.
We verify that the two end faces overlap in the following three steps.

\begin{description}
\item[Step 1.] Compute the coordinates of the vertices of the partial unfolding as intervals.
\item[Step 2.] Divide each of the two end faces into triangles, and choose a point that is likely to lie in the interior of a triangle of each face.
\item[Step 3.] Verify that this point lies on the inner side of each of the six edges of the two triangles. On which side a point lies is given by the sign of a value, so we verify that the interval of this value contains only positive numbers.
\end{description}

\subsection{Counting non-overlapping edge unfoldings}
\label{subsec:counting}

By Lemma~\ref{lem:tree}, the number of edge unfoldings of $P$ is equal to the number of spanning trees of $G_P$.
The spanning trees can be counted using a \emph{zero-suppressed binary decision diagram} (\emph{ZDD})~\cite{Min93}, a compact data structure for representing families of sets~\cite{KIIM17}.
However, this number includes the overlapping edge unfoldings as well.
Shiota et al.\ therefore proposed a method for counting only the non-overlapping edge unfoldings~\cite{SEG+25}.
It consists of the following three steps.

\begin{description}
\item[Step 1.] Using rotational unfolding, enumerate all path partial unfoldings whose two end faces overlap. These are called \emph{minimal overlapping partial unfoldings} (\emph{MOPUs}).
\item[Step 2.] Construct a ZDD that represents all spanning trees of $G_P$.
\item[Step 3.] Using the subsetting technique~\cite{IM13}, remove from the ZDD of Step~2 every spanning tree that contains the path of some MOPU.
\end{description}

If a spanning tree contains the path of some MOPU, that MOPU appears in the corresponding edge unfolding, so every edge unfolding removed in Step~3 overlaps.
Conversely, by Lemma~\ref{lem:path}, the spanning tree corresponding to an overlapping edge unfolding contains the path of some MOPU, so every overlapping edge unfolding is removed in Step~3.
Hence the number of remaining spanning trees is the number of non-overlapping edge unfoldings.
In particular, if this number is zero, then every edge unfolding of $P$ overlaps.

\section{Construction of the five polyhedra}
\label{sec:construction}

A topologically convex polyhedron is determined by a polyhedral graph and the coordinates of its vertices.
Herein, we first fix a polyhedral graph and then search for vertex coordinates for which every edge unfolding overlaps.
Only one polyhedral graph has 4 vertices (see \figurename~\ref{fig:graphs})~\cite{OEIS26}.
Every three of its four vertices form a face, so the only polyhedra with this graph are the tetrahedra.
The following theorem is known.

\begin{theorem}[\cite{DiB90}, Theorem 3.2.1]
\label{thm:tetra}
Every tetrahedron has a non-overlapping edge unfolding.
\end{theorem}

A polyhedron with 4 faces is a tetrahedron as well, so Theorem~\ref{thm:tetra} gives the following corollary.

\begin{corollary}
\label{cor:lower}
Every ununfoldable polyhedron has at least 5 vertices and at least 5 faces.
\end{corollary}

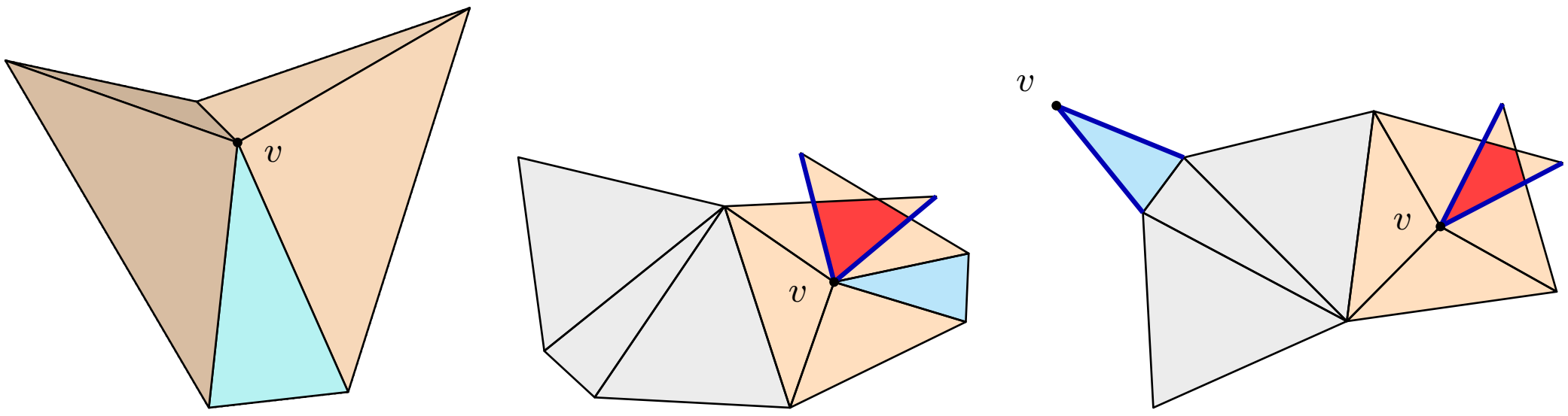
\begin{figure}[tb]
\centering
\begin{tabular}{@{}c@{\hspace{3mm}}c@{\hspace{3mm}}c@{}}
\begin{tikzpicture}[x=58.9143pt, y=58.9143pt, baseline=(low), line join=round, line width=0.5pt]
  \coordinate (low) at (0,-1.1261);
  \draw[densely dotted] (0.0000,0.0000) -- (0.9848,0.5712);
  \draw[densely dotted] (0.0000,0.0000) -- (-0.1736,0.1734);
  \draw[densely dotted] (0.0000,0.0000) -- (-0.9848,0.3480);
  \draw[densely dotted] (0.0000,0.0000) -- (-0.1218,-1.1261);
  \draw[densely dotted] (0.0000,0.0000) -- (0.4691,-1.0592);
  \draw[densely dotted] (0.9848,0.5712) -- (-0.1736,0.1734);
  \draw[densely dotted] (0.9848,0.5712) -- (0.4691,-1.0592);
  \draw[densely dotted] (-0.1736,0.1734) -- (-0.9848,0.3480);
  \draw[densely dotted] (-0.1736,0.1734) -- (-0.1218,-1.1261);
  \draw[densely dotted] (-0.1736,0.1734) -- (0.4691,-1.0592);
  \draw[densely dotted] (-0.9848,0.3480) -- (-0.1218,-1.1261);
  \draw[densely dotted] (-0.1218,-1.1261) -- (0.4691,-1.0592);
  \filldraw[fill={rgb,1:red,0.930;green,0.814;blue,0.697}] (0.0000,0.0000) -- (0.9848,0.5712) -- (-0.1736,0.1734) -- cycle;
  \filldraw[fill={rgb,1:red,0.801;green,0.701;blue,0.601}] (0.0000,0.0000) -- (-0.1736,0.1734) -- (-0.9848,0.3480) -- cycle;
  \filldraw[fill={rgb,1:red,0.969;green,0.848;blue,0.727}] (0.0000,0.0000) -- (0.4691,-1.0592) -- (0.9848,0.5712) -- cycle;
  \filldraw[fill={rgb,1:red,0.713;green,0.950;blue,0.950}] (0.0000,0.0000) -- (-0.1218,-1.1261) -- (0.4691,-1.0592) -- cycle;
  \filldraw[fill={rgb,1:red,0.848;green,0.742;blue,0.636}] (0.0000,0.0000) -- (-0.9848,0.3480) -- (-0.1218,-1.1261) -- cycle;
  \fill (0.0000,0.0000) circle (1.2pt);
  \node[font=\small, inner sep=0pt] at ([shift={(342.0:9.5pt)}]0.0000,0.0000) {$v$};
\end{tikzpicture} & \begin{tikzpicture}[x=28.5585pt, y=28.5585pt, baseline=(low), line join=round, line width=0.5pt]
  \coordinate (low) at (0,-1.1006);
  \fill[orange!25] (0.0000,0.0000) -- (0.8934,0.7496) -- (-0.9593,0.6631) -- cycle;
  \fill[orange!25] (0.0000,0.0000) -- (-0.9593,0.6631) -- (-0.3855,-1.1006) -- cycle;
  \fill[orange!25] (0.0000,0.0000) -- (-0.3855,-1.1006) -- (1.1524,-0.3491) -- cycle;
  \fill[cyan!25] (0.0000,0.0000) -- (1.1524,-0.3491) -- (1.1778,0.2504) -- cycle;
  \fill[orange!25] (0.0000,0.0000) -- (1.1778,0.2504) -- (-0.2910,1.1293) -- cycle;
  \fill[gray!15] (-0.9593,0.6631) -- (-2.0948,-1.0105) -- (-0.3855,-1.1006) -- cycle;
  \fill[gray!15] (-0.9593,0.6631) -- (-2.5359,-0.6037) -- (-2.0948,-1.0105) -- cycle;
  \fill[gray!15] (-0.9593,0.6631) -- (-2.7636,1.0928) -- (-2.5359,-0.6037) -- cycle;
  \fill[red!75] (0.3833,0.7258) -- (-0.1802,0.6995) -- (0.0000,0.0000) -- (0.6645,0.5576) -- cycle;
  \draw (0.0000,0.0000) -- (0.8934,0.7496) -- (-0.9593,0.6631) -- cycle;
  \draw (0.0000,0.0000) -- (-0.9593,0.6631) -- (-0.3855,-1.1006) -- cycle;
  \draw (0.0000,0.0000) -- (-0.3855,-1.1006) -- (1.1524,-0.3491) -- cycle;
  \draw (0.0000,0.0000) -- (1.1524,-0.3491) -- (1.1778,0.2504) -- cycle;
  \draw (0.0000,0.0000) -- (1.1778,0.2504) -- (-0.2910,1.1293) -- cycle;
  \draw (-0.9593,0.6631) -- (-2.0948,-1.0105) -- (-0.3855,-1.1006) -- cycle;
  \draw (-0.9593,0.6631) -- (-2.5359,-0.6037) -- (-2.0948,-1.0105) -- cycle;
  \draw (-0.9593,0.6631) -- (-2.7636,1.0928) -- (-2.5359,-0.6037) -- cycle;
  \draw[blue!70!black, line width=1.2pt] (0.0000,0.0000) -- (0.8934,0.7496);
  \draw[blue!70!black, line width=1.2pt] (-0.2910,1.1293) -- (0.0000,0.0000);
  \fill (0.0000,0.0000) circle (1.2pt);
  \node[font=\small, inner sep=0pt] at ([shift={(198.0:9.5pt)}]0.0000,0.0000) {$v$};
\end{tikzpicture} & \begin{tikzpicture}[x=28.5585pt, y=28.5585pt, baseline=(low), line join=round, line width=0.5pt]
  \coordinate (low) at (0,-1.5869);
  \fill[orange!25] (-0.0000,0.0000) -- (-0.5831,1.0100) -- (-0.8196,-0.8296) -- cycle;
  \fill[orange!25] (-0.0000,0.0000) -- (-0.8196,-0.8296) -- (1.0170,-0.5707) -- cycle;
  \fill[orange!25] (-0.0000,0.0000) -- (1.0170,-0.5707) -- (0.5439,1.0743) -- cycle;
  \fill[cyan!25] (-3.3610,1.0588) -- (-2.6038,0.1224) -- (-2.2460,0.6040) -- cycle;
  \fill[orange!25] (-0.0000,0.0000) -- (1.0676,0.5570) -- (-0.5831,1.0100) -- cycle;
  \fill[gray!15] (-0.8196,-0.8296) -- (-2.6038,0.1224) -- (-2.5127,-1.5869) -- cycle;
  \fill[gray!15] (-0.8196,-0.8296) -- (-2.2460,0.6040) -- (-2.6038,0.1224) -- cycle;
  \fill[gray!15] (-0.8196,-0.8296) -- (-0.5831,1.0100) -- (-2.2460,0.6040) -- cycle;
  \fill[red!75] (0.3778,0.7463) -- (0.0000,0.0000) -- (0.0000,0.0000) -- (0.7416,0.3869) -- (0.6606,0.6687) -- cycle;
  \draw (-0.0000,0.0000) -- (-0.5831,1.0100) -- (-0.8196,-0.8296) -- cycle;
  \draw (-0.0000,0.0000) -- (-0.8196,-0.8296) -- (1.0170,-0.5707) -- cycle;
  \draw (-0.0000,0.0000) -- (1.0170,-0.5707) -- (0.5439,1.0743) -- cycle;
  \draw (-3.3610,1.0588) -- (-2.6038,0.1224) -- (-2.2460,0.6040) -- cycle;
  \draw (-0.0000,0.0000) -- (1.0676,0.5570) -- (-0.5831,1.0100) -- cycle;
  \draw (-0.8196,-0.8296) -- (-2.6038,0.1224) -- (-2.5127,-1.5869) -- cycle;
  \draw (-0.8196,-0.8296) -- (-2.2460,0.6040) -- (-2.6038,0.1224) -- cycle;
  \draw (-0.8196,-0.8296) -- (-0.5831,1.0100) -- (-2.2460,0.6040) -- cycle;
  \draw[blue!70!black, line width=1.2pt] (0.5439,1.0743) -- (-0.0000,0.0000);
  \draw[blue!70!black, line width=1.2pt] (-3.3610,1.0588) -- (-2.6038,0.1224);
  \draw[blue!70!black, line width=1.2pt] (-2.2460,0.6040) -- (-3.3610,1.0588);
  \draw[blue!70!black, line width=1.2pt] (-0.0000,0.0000) -- (1.0676,0.5570);
  \fill (-0.0000,0.0000) circle (1.2pt);
  \node[font=\small, inner sep=0pt] at ([shift={(172.7:9.5pt)}]-0.0000,0.0000) {$v$};
  \fill (-3.3610,1.0588) circle (1.2pt);
  \node[font=\small, inner sep=0pt] at ([shift={(143.4:9.5pt)}]-3.3610,1.0588) {$v$};
\end{tikzpicture}\\
(a) & (b) & (c)
\end{tabular}
\caption{A schematic polyhedron with a negative-curvature vertex $v$, and two of its edge unfoldings. The sum of the angles at $v$ is about $424^\circ$. The edges cut at $v$ are shown in blue, and the overlaps in red. (a) The polyhedron before it is unfolded. The light blue face has an angle of about $29^\circ$ at $v$. (b) An edge unfolding in which only one edge is cut at $v$. (c) An edge unfolding in which the two edges on both sides of the light blue face are cut at $v$. The sum of the angles of the other four faces is about $396^\circ$.}
\label{fig:negv}
\end{figure}

In what follows, we start with the polyhedral graphs with 5 vertices.
In an edge unfolding, the faces around each vertex are flattened onto the plane.
For a vertex $v$, let $\theta(v)$ be the sum of the angles at $v$ of the faces incident to $v$; the \emph{curvature} of $v$ is $2\pi - \theta(v)$~\cite{ADE+22}.
At a negative-curvature vertex, the sum of the angles exceeds $2\pi$, so an edge unfolding can overlap depending on how the edges around the vertex are cut (see \figurename~\ref{fig:negv}).
The following two lemmas are known about such overlaps.

\begin{lemma}[\cite{BDE+03}, Lemma 5]
\label{lem:negative}
An edge unfolding in which only one edge is cut at a negative-curvature vertex overlaps.
\end{lemma}

\begin{lemma}[\cite{Luc06}, Lemma 4.2.1]
\label{lem:local}
In an edge unfolding, the edges cut at a vertex $v$ divide the faces around $v$ into groups of consecutive faces.
If the sum of the angles at $v$ of the faces in one of these groups exceeds $2\pi$, then the edge unfolding overlaps.
\end{lemma}

If we fix in advance the set $N$ of vertices whose curvature is made negative, then by Lemma~\ref{lem:negative} every edge unfolding in which only one edge is cut at some vertex of $N$ overlaps, regardless of the coordinates (see \figurename~\ref{fig:negv}~(b)).
Moreover, whenever the coordinates are fixed, we know that the edge unfoldings satisfying the condition of Lemma~\ref{lem:local} overlap as well, without flattening the faces onto the plane (see \figurename~\ref{fig:negv}~(c)).
Focusing on this, we search for the coordinates by the procedure in Algorithm~\ref{alg:search}, reducing the number of edge unfoldings whose overlap must be examined.
We explain each line below.

\begin{algorithm}[tb]
\caption{Searching for the vertex coordinates of an ununfoldable polyhedron}
\label{alg:search}
\begin{algorithmic}[1]
\Require A polyhedral graph $G$ and a set $N$ of vertices whose curvature is made negative
\Ensure Vertex coordinates $V$
\State $\mathcal{U} \gets$ the set of edge unfoldings that satisfy the condition of Lemma~\ref{lem:negative} at no vertex of $N$\label{line:U}
\Repeat
  \State Choose at random vertex coordinates $V$ of a polyhedron whose graph is $G$\label{line:start}
  \State Move $V$ until every vertex of $N$ has negative curvature\label{line:neg}
  \Repeat
    \State \longstate{$\mathcal{U}_V \gets$ the set of edge unfoldings in $\mathcal{U}$ that do not satisfy the condition of Lemma~\ref{lem:local} for $V$}\label{line:UV}
    \State $J(V) \gets \sum_{U \in \mathcal{U}_V} \max\{0,\, m - d_V(U)\}$\label{line:J}
    \If{$J(V) = 0$}\label{line:if}
      \State \Return $V$\label{line:return}
    \EndIf
    \State \longstate{Move $V$ so that $J(V)$ decreases, while keeping it a polyhedron and the curvature of every vertex of $N$ negative}\label{line:move}
  \Until{the number of evaluations reaches the limit}\label{line:evals}
\Until{the computation time reaches the limit}\label{line:time}
\end{algorithmic}
\end{algorithm}

\linehead{Line~\ref{line:U}: Initialization of $\mathcal{U}$.}
As long as the vertices of $N$ have negative curvature, an edge unfolding in which only one edge is cut at some vertex of $N$ overlaps regardless of the coordinates, by Lemma~\ref{lem:negative}.
We therefore remove these edge unfoldings in advance, and let $\mathcal{U}$ be the set of the remaining ones, that is, of the edge unfoldings in which at least two edges are cut at every vertex of $N$.

\linehead{Line~\ref{line:start}: Initialization of the coordinates $V$.}
We write $V$ for the vertex coordinates, that is, an assignment of a point in three-dimensional space to each vertex of $G$.
We choose $V$ at random, and discard it and choose again if two of the faces intersect.
Here, the vertices of each face with four or more vertices are chosen on a common plane.
This gives the vertex coordinates of a polyhedron whose graph is $G$.

\linehead{Line~\ref{line:neg}: Adjustment of the curvature of the vertices of $N$.}
Using CMA-ES, we move $V$ while keeping it a polyhedron, until the sum of the angles exceeds $2\pi$ (the curvature becomes negative) at every vertex of $N$.
CMA-ES~\cite{HO01} is a method that generates many coordinates at random and gradually changes how they are generated so that they approach the good ones among them.
In this line, coordinates are better if the sums of the angles at the vertices of $N$ are larger.
We continue until each sum exceeds a value slightly larger than $2\pi$, so that the curvature remains negative after the coordinates are rounded to integers.

\linehead{Line~\ref{line:UV}: Construction of $\mathcal{U}_V$.}
First, we compute the angles of every face for the coordinates $V$.
Then, for each edge unfolding in $\mathcal{U}$, we divide the faces around each vertex into groups by the edges cut at the vertex, and compute the sum of the angles of each group.
If this sum exceeds $2\pi$ for some group, the edge unfolding overlaps by Lemma~\ref{lem:local}, so we remove it without flattening the faces onto the plane, and let $\mathcal{U}_V$ be the set of the remaining ones.
As in Line~\ref{line:neg}, we use a value slightly larger than $2\pi$ instead of $2\pi$ here, so that the outcome does not change after the coordinates are rounded to integers.

\begin{figure}[tb]
\centering
\begin{tikzpicture}[x=26.0pt, y=26.0pt, line join=round, line width=0.5pt]
  \fill[orange!25] (0.0000,0.0000) -- (4.0000,0.0000) -- (1.2000,2.6000) -- cycle;
  \fill[cyan!25] (2.2000,0.7000) -- (5.4000,1.9000) -- (2.4000,3.1000) -- cycle;
  \fill[red!75] (2.2751,1.6017) -- (2.2000,0.7000) -- (2.9452,0.9795) -- cycle;
  \draw (0.0000,0.0000) -- (4.0000,0.0000) -- (1.2000,2.6000) -- cycle;
  \draw (2.2000,0.7000) -- (5.4000,1.9000) -- (2.4000,3.1000) -- cycle;
  \draw[densely dashed] (2.6844,1.2216) -- (5.8844,2.4216) -- (2.8844,3.6216) -- cycle;
  \draw[-latex, line width=0.8pt] (2.2000,0.7000) -- (2.6844,1.2216);
  \node[font=\small] at (1.3833,0.6667) {$s$};
  \node[font=\small] at (3.8333,2.0000) {$t$};
\end{tikzpicture}
\caption{The depth of the overlap. The interiors of the triangles $s$ and $t$ intersect in the red region. Translating $t$ by the arrow (dashed) makes their interiors disjoint.}
\label{fig:depth}
\end{figure}
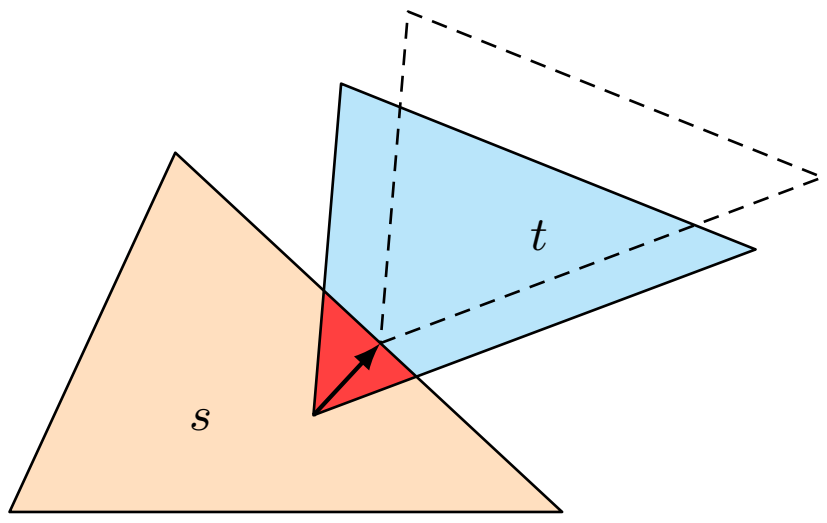

\begin{figure}[tb]
\centering
\begin{tabular}{@{}c@{\hspace{10mm}}c@{}}
\begin{tikzpicture}[x=30.0pt, y=30.0pt, line join=round, line width=0.5pt]
  \filldraw[fill=orange!25] (0.0000,0.3000) -- (1.5000,0.0000) -- (1.5000,1.9000) -- cycle;
  \filldraw[fill=cyan!25] (2.3000,0.8000) -- (3.6000,0.1000) -- (3.3000,2.0000) -- cycle;
  \draw[-latex, gray] (-0.2500,-0.4500) -- (3.9500,-0.4500);
  \draw[densely dotted, gray] (0.0000,0.3000) -- (-0.0000,-0.4500);
  \draw[densely dotted, gray] (1.5000,0.0000) -- (1.5000,-0.4500);
  \draw[densely dotted, gray] (2.3000,0.8000) -- (2.3000,-0.4500);
  \draw[densely dotted, gray] (3.6000,0.1000) -- (3.6000,-0.4500);
  \draw[black!45, line width=2pt] (-0.0000,-0.4500) -- (1.5000,-0.4500);
  \draw[black!45, line width=2pt] (2.3000,-0.4500) -- (3.6000,-0.4500);
  \draw[red!75, line width=2pt] (1.5000,-0.4500) -- (2.3000,-0.4500);
  \node[font=\small] at (1.0000,0.7333) {$s$};
  \node[font=\small] at (3.0667,0.9667) {$t$};
\end{tikzpicture} & \begin{tikzpicture}[x=30.0pt, y=30.0pt, line join=round, line width=0.5pt]
  \filldraw[fill=orange!25] (0,0) -- (1.4095,-0.5130) -- (0.2084,1.1818) -- cycle;
  \filldraw[fill=orange!25] (0,0) -- (0.2084,1.1818) -- (-1.5455,-0.4141) -- cycle;
  \filldraw[fill=orange!25] (0,0) -- (-1.5455,-0.4141) -- (0.3494,-1.3040) -- cycle;
  \fill[red!25] (0,0) -- (285:0.9) arc[start angle=285, end angle=340, radius=0.9] -- cycle;
  \draw[red!75, line width=1pt] (285:0.9) arc[start angle=285, end angle=340, radius=0.9];
  \draw[blue!70!black, line width=1.2pt] (0,0) -- (1.4095,-0.5130);
  \draw[blue!70!black, line width=1.2pt] (0,0) -- (0.3494,-1.3040);
  \fill (0,0) circle (1.2pt);
  \node[font=\small, inner sep=0pt] at ([shift={(240.0:8pt)}]0,0) {$v$};
\end{tikzpicture}\\
(a) & (b)
\end{tabular}
\caption{The closeness of two faces in a non-overlapping edge unfolding. (a) The gap between two triangles $s$ and $t$ that share no vertex. It is the maximum, over the six directions perpendicular to their edges, of the distance between the projections of the two triangles onto that direction (red). (b) The amount by which the sum of the angles of a group falls short of $2\pi$ (red). The edges cut at $v$ are shown in blue.}
\label{fig:gap}
\end{figure}
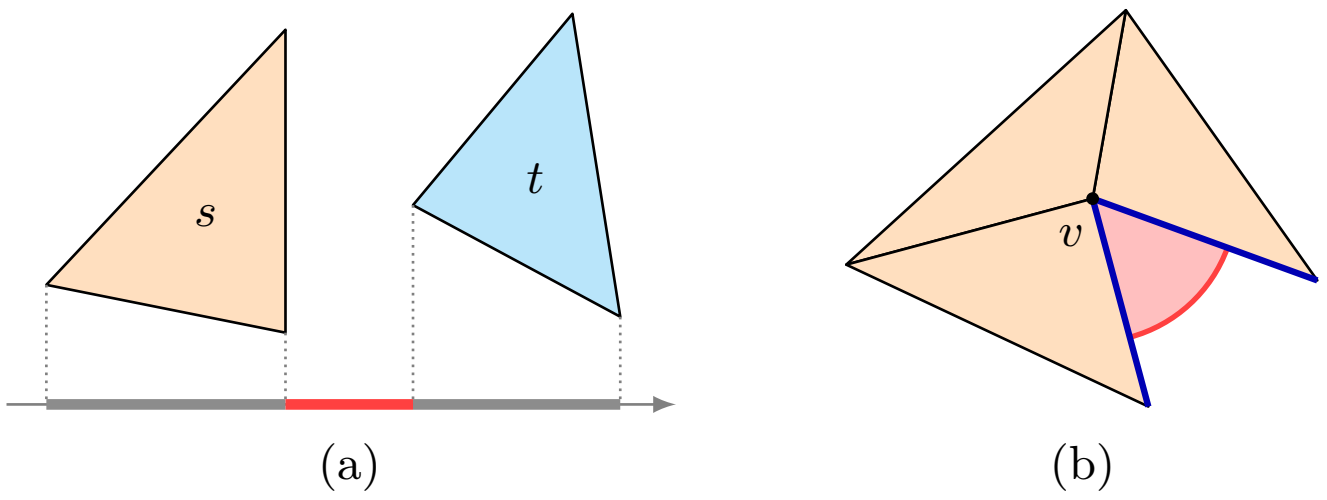

\linehead{Line~\ref{line:J}: Computation of $J(V)$.}
For two triangles in the plane whose interiors intersect, the \emph{depth of the overlap} is the minimum distance by which one of them must be translated so that their interiors no longer intersect (see \figurename~\ref{fig:depth}).
We divide each face with four or more vertices into triangles by diagonals.
For each edge unfolding $U$ in $\mathcal{U}_V$, we flatten the faces onto the plane, and let $d_V(U)$ be the maximum depth of the overlap over all pairs of triangles that belong to different faces.
If $U$ does not overlap, we measure how close it is to overlapping by the following two quantities (see \figurename~\ref{fig:gap}).
\begin{enumerate}[(1)]
\item The gap between two triangles that belong to different faces and share no vertex. This is the maximum, over the directions perpendicular to their six edges, of the distance between the projections of the two triangles onto that direction.
\item The amount $\delta$ by which the sum of the angles of a group falls short of $2\pi$. Two triangles sharing a vertex have gap $0$, so we measure their closeness by this quantity instead.
\end{enumerate}
Note that both the depth of the overlap and the gap in (1) are divided by the average length of the edges of the polyhedron.
Then $\delta$ is the length of the arc of the gap at distance $1$ from the vertex, so it is on the same scale as (1).
In both quantities, a smaller value means that the two faces are closer.
We therefore let $d_V(U)$ be the negative of the minimum of these quantities.
Let $m > 0$ be the target depth of the overlap.
It serves as a margin so that the overlap is not lost after the coordinates are rounded to integers; herein, we set $m = 0.02$.
We regard an edge unfolding $U$ as overlapping sufficiently if $d_V(U) \geq m$; otherwise, we call the difference $m - d_V(U)$ the shortfall of $U$.
We define $J(V)$ as the sum of the shortfalls of all edge unfoldings in $\mathcal{U}_V$.

\linehead{Lines~\ref{line:if}--\ref{line:return}: Check of the termination condition.}
If $J(V) = 0$, then every edge unfolding in $\mathcal{U}_V$ has an overlap of depth at least $m$.
The edge unfoldings removed in Lines~\ref{line:U} and~\ref{line:UV} overlap as well, by Lemmas~\ref{lem:negative} and~\ref{lem:local}.
Hence we return $V$ as the coordinates of a candidate for a polyhedron all of whose edge unfoldings overlap.
We call it only a candidate, because these computations use floating-point arithmetic and do not prove that every edge unfolding overlaps.
Therefore, we round the obtained coordinates to integers and then verify them rigorously by the method of Section~\ref{sec:overlap}.

\linehead{Line~\ref{line:move}: Update of the coordinates $V$.}
As in Line~\ref{line:neg}, we move $V$ using CMA-ES, while keeping it a polyhedron and the curvature of every vertex of $N$ negative.
In this line, coordinates are better if $J(V)$ is smaller.
Since the angles of the faces and the shapes of the edge unfoldings change with the coordinates, we repeat the computation from Line~\ref{line:UV} for the new $V$.

\linehead{Lines~\ref{line:evals}--\ref{line:time}: Repetition of the search.}
Since CMA-ES may stop before $J(V)$ reaches $0$, we limit the number of evaluations; when the limit is reached, we return to Line~\ref{line:start} and choose the coordinates again.

\begin{figure}[tb]
\centering
\begin{tabular}{@{}c@{\hspace{8mm}}c@{\hspace{8mm}}c@{}}
\begin{tikzpicture}[x=1pt, y=1pt, line join=round, line width=0.5pt]
  \draw (0.00,45.00) -- (-45.00,0.00);
  \draw (0.00,45.00) -- (45.00,-0.00);
  \draw (0.00,45.00) -- (-0.00,-0.00);
  \draw (-45.00,0.00) -- (-0.00,-45.00);
  \draw (-45.00,0.00) -- (-0.00,-0.00);
  \draw (-0.00,-45.00) -- (45.00,-0.00);
  \draw (-0.00,-45.00) -- (-0.00,-0.00);
  \draw (45.00,-0.00) -- (-0.00,-0.00);
  \filldraw[fill=white, draw=black] (0.00,45.00) circle (4.7pt);
  \node[font=\footnotesize, text=black, inner sep=0pt, anchor=base] at (0.00,42.90) {$a$};
  \filldraw[fill=white, draw=black] (-45.00,0.00) circle (4.7pt);
  \node[font=\footnotesize, text=black, inner sep=0pt, anchor=base] at (-45.00,-2.10) {$b$};
  \filldraw[fill=white, draw=black] (-0.00,-45.00) circle (4.7pt);
  \node[font=\footnotesize, text=black, inner sep=0pt, anchor=base] at (-0.00,-47.10) {$c$};
  \filldraw[fill=black, draw=black] (45.00,-0.00) circle (4.7pt);
  \node[font=\footnotesize, text=white, inner sep=0pt, anchor=base] at (45.00,-2.10) {$d$};
  \filldraw[fill=black, draw=black] (-0.00,-0.00) circle (4.7pt);
  \node[font=\footnotesize, text=white, inner sep=0pt, anchor=base] at (-0.00,-2.10) {$p$};
\end{tikzpicture} & \begin{tikzpicture}[x=1pt, y=1pt, line join=round, line width=0.5pt]
  \draw (3.10,-10.36) -- (-16.88,-10.97);
  \draw (3.10,-10.36) -- (-0.00,-45.00);
  \draw (3.10,-10.36) -- (23.34,3.71);
  \draw (45.00,-0.00) -- (0.00,45.00);
  \draw (45.00,-0.00) -- (-0.00,-45.00);
  \draw (45.00,-0.00) -- (23.34,3.71);
  \draw (0.00,45.00) -- (-45.00,0.00);
  \draw (0.00,45.00) -- (23.34,3.71);
  \draw (-45.00,0.00) -- (-16.88,-10.97);
  \draw (-45.00,0.00) -- (-0.00,-45.00);
  \draw (-45.00,0.00) -- (23.34,3.71);
  \draw (-16.88,-10.97) -- (-0.00,-45.00);
  \draw (-0.00,-45.00) -- (23.34,3.71);
  \filldraw[fill=white, draw=black] (3.10,-10.36) circle (4.7pt);
  \node[font=\footnotesize, text=black, inner sep=0pt, anchor=base] at (3.10,-12.46) {$a$};
  \filldraw[fill=white, draw=black] (45.00,-0.00) circle (4.7pt);
  \node[font=\footnotesize, text=black, inner sep=0pt, anchor=base] at (45.00,-2.10) {$b$};
  \filldraw[fill=white, draw=black] (0.00,45.00) circle (4.7pt);
  \node[font=\footnotesize, text=black, inner sep=0pt, anchor=base] at (0.00,42.90) {$c$};
  \filldraw[fill=black, draw=black] (-45.00,0.00) circle (4.7pt);
  \node[font=\footnotesize, text=white, inner sep=0pt, anchor=base] at (-45.00,-2.10) {$d$};
  \filldraw[fill=white, draw=black] (-16.88,-10.97) circle (4.7pt);
  \node[font=\footnotesize, text=black, inner sep=0pt, anchor=base] at (-16.88,-13.07) {$e$};
  \filldraw[fill=black, draw=black] (-0.00,-45.00) circle (4.7pt);
  \node[font=\footnotesize, text=white, inner sep=0pt, anchor=base] at (-0.00,-47.10) {$f$};
  \filldraw[fill=black, draw=black] (23.34,3.71) circle (4.7pt);
  \node[font=\footnotesize, text=white, inner sep=0pt, anchor=base] at (23.34,1.61) {$g$};
\end{tikzpicture} & \begin{tikzpicture}[x=1pt, y=1pt, line join=round, line width=0.5pt]
  \draw (0.00,60.00) -- (51.96,-30.00);
  \draw (0.00,60.00) -- (-51.96,-30.00);
  \draw (0.00,60.00) -- (0.19,21.46);
  \draw (0.00,60.00) -- (-26.33,-12.09);
  \draw (0.00,60.00) -- (28.54,-16.57);
  \draw (51.96,-30.00) -- (-51.96,-30.00);
  \draw (51.96,-30.00) -- (28.54,-16.57);
  \draw (-51.96,-30.00) -- (-26.33,-12.09);
  \draw (-51.96,-30.00) -- (28.54,-16.57);
  \draw (-0.08,-0.92) -- (0.19,21.46);
  \draw (-0.08,-0.92) -- (-26.33,-12.09);
  \draw (-0.08,-0.92) -- (28.54,-16.57);
  \draw (0.19,21.46) -- (-26.33,-12.09);
  \draw (0.19,21.46) -- (28.54,-16.57);
  \draw (-26.33,-12.09) -- (28.54,-16.57);
  \filldraw[fill=black, draw=black] (0.00,60.00) circle (4.7pt);
  \node[font=\footnotesize, text=white, inner sep=0pt, anchor=base] at (0.00,57.90) {$a$};
  \filldraw[fill=white, draw=black] (51.96,-30.00) circle (4.7pt);
  \node[font=\footnotesize, text=black, inner sep=0pt, anchor=base] at (51.96,-32.10) {$b$};
  \filldraw[fill=white, draw=black] (-51.96,-30.00) circle (4.7pt);
  \node[font=\footnotesize, text=black, inner sep=0pt, anchor=base] at (-51.96,-32.10) {$c$};
  \filldraw[fill=white, draw=black] (-0.08,-0.92) circle (4.7pt);
  \node[font=\footnotesize, text=black, inner sep=0pt, anchor=base] at (-0.08,-3.02) {$d$};
  \filldraw[fill=white, draw=black] (0.19,21.46) circle (4.7pt);
  \node[font=\footnotesize, text=black, inner sep=0pt, anchor=base] at (0.19,19.36) {$e$};
  \filldraw[fill=black, draw=black] (-26.33,-12.09) circle (4.7pt);
  \node[font=\footnotesize, text=white, inner sep=0pt, anchor=base] at (-26.33,-14.19) {$f$};
  \filldraw[fill=black, draw=black] (28.54,-16.57) circle (4.7pt);
  \node[font=\footnotesize, text=white, inner sep=0pt, anchor=base] at (28.54,-18.67) {$g$};
\end{tikzpicture}\\
(a) \ex{Q} & (b) \ex{CF7} & (c) \ex{T7}
\end{tabular}\\[2mm]
\begin{tabular}{@{}c@{\hspace{12mm}}c@{}}
\begin{tikzpicture}[x=1pt, y=1pt, line join=round, line width=0.5pt]
  \draw (51.96,-30.00) -- (-51.96,-30.00);
  \draw (51.96,-30.00) -- (0.00,60.00);
  \draw (51.96,-30.00) -- (33.18,-16.11);
  \draw (51.96,-30.00) -- (9.28,-20.64);
  \draw (-26.24,-16.81) -- (-51.96,-30.00);
  \draw (-26.24,-16.81) -- (-23.99,0.13);
  \draw (-26.24,-16.81) -- (9.28,-20.64);
  \draw (-51.96,-30.00) -- (0.00,60.00);
  \draw (-51.96,-30.00) -- (-23.99,0.13);
  \draw (-51.96,-30.00) -- (9.28,-20.64);
  \draw (0.00,60.00) -- (-3.07,28.40);
  \draw (0.00,60.00) -- (-23.99,0.13);
  \draw (0.00,60.00) -- (33.18,-16.11);
  \draw (0.00,60.00) -- (9.16,16.78);
  \draw (-3.07,28.40) -- (-23.99,0.13);
  \draw (-3.07,28.40) -- (9.16,16.78);
  \draw (-23.99,0.13) -- (8.89,-0.03);
  \draw (-23.99,0.13) -- (33.18,-16.11);
  \draw (-23.99,0.13) -- (9.16,16.78);
  \draw (-23.99,0.13) -- (9.28,-20.64);
  \draw (8.89,-0.03) -- (33.18,-16.11);
  \draw (8.89,-0.03) -- (9.16,16.78);
  \draw (33.18,-16.11) -- (9.16,16.78);
  \draw (33.18,-16.11) -- (9.28,-20.64);
  \filldraw[fill=white, draw=black] (51.96,-30.00) circle (4.7pt);
  \node[font=\footnotesize, text=black, inner sep=0pt, anchor=base] at (51.96,-32.10) {$a$};
  \filldraw[fill=white, draw=black] (-26.24,-16.81) circle (4.7pt);
  \node[font=\footnotesize, text=black, inner sep=0pt, anchor=base] at (-26.24,-18.91) {$b$};
  \filldraw[fill=black, draw=black] (-51.96,-30.00) circle (4.7pt);
  \node[font=\footnotesize, text=white, inner sep=0pt, anchor=base] at (-51.96,-32.10) {$c$};
  \filldraw[fill=black, draw=black] (0.00,60.00) circle (4.7pt);
  \node[font=\footnotesize, text=white, inner sep=0pt, anchor=base] at (0.00,57.90) {$d$};
  \filldraw[fill=white, draw=black] (-3.07,28.40) circle (4.7pt);
  \node[font=\footnotesize, text=black, inner sep=0pt, anchor=base] at (-3.07,26.30) {$e$};
  \filldraw[fill=black, draw=black] (-23.99,0.13) circle (4.7pt);
  \node[font=\footnotesize, text=white, inner sep=0pt, anchor=base] at (-23.99,-1.97) {$f$};
  \filldraw[fill=white, draw=black] (8.89,-0.03) circle (4.7pt);
  \node[font=\footnotesize, text=black, inner sep=0pt, anchor=base] at (8.89,-2.12) {$g$};
  \filldraw[fill=black, draw=black] (33.18,-16.11) circle (4.7pt);
  \node[font=\footnotesize, text=white, inner sep=0pt, anchor=base] at (33.18,-18.21) {$h$};
  \filldraw[fill=black, draw=black] (9.16,16.78) circle (4.7pt);
  \node[font=\footnotesize, text=white, inner sep=0pt, anchor=base] at (9.16,14.68) {$i$};
  \filldraw[fill=black, draw=black] (9.28,-20.64) circle (4.7pt);
  \node[font=\footnotesize, text=white, inner sep=0pt, anchor=base] at (9.28,-22.74) {$j$};
\end{tikzpicture} & \begin{tikzpicture}[x=1pt, y=1pt, line join=round, line width=0.5pt]
  \draw (0.00,60.00) -- (25.83,-0.74);
  \draw (0.00,60.00) -- (51.96,-30.00);
  \draw (0.00,60.00) -- (-6.16,32.63);
  \draw (0.00,60.00) -- (-51.96,-30.00);
  \draw (0.00,60.00) -- (6.99,-21.71);
  \draw (0.00,60.00) -- (12.49,9.31);
  \draw (25.83,-0.74) -- (51.96,-30.00);
  \draw (25.83,-0.74) -- (6.99,-21.71);
  \draw (25.83,-0.74) -- (12.49,9.31);
  \draw (25.83,-0.74) -- (27.86,-16.96);
  \draw (51.96,-30.00) -- (-51.96,-30.00);
  \draw (51.96,-30.00) -- (6.99,-21.71);
  \draw (51.96,-30.00) -- (27.86,-16.96);
  \draw (-21.88,-2.65) -- (-6.16,32.63);
  \draw (-21.88,-2.65) -- (-51.96,-30.00);
  \draw (-21.88,-2.65) -- (6.99,-21.71);
  \draw (-21.88,-2.65) -- (-8.23,6.02);
  \draw (-21.88,-2.65) -- (-26.08,-18.23);
  \draw (-6.16,32.63) -- (-51.96,-30.00);
  \draw (-6.16,32.63) -- (6.99,-21.71);
  \draw (-6.16,32.63) -- (-8.23,6.02);
  \draw (-51.96,-30.00) -- (6.99,-21.71);
  \draw (-51.96,-30.00) -- (-26.08,-18.23);
  \draw (6.99,-21.71) -- (12.49,9.31);
  \draw (6.99,-21.71) -- (27.86,-16.96);
  \draw (6.99,-21.71) -- (-8.23,6.02);
  \draw (6.99,-21.71) -- (-26.08,-18.23);
  \filldraw[fill=black, draw=black] (0.00,60.00) circle (4.7pt);
  \node[font=\footnotesize, text=white, inner sep=0pt, anchor=base] at (0.00,57.90) {$a$};
  \filldraw[fill=black, draw=black] (25.83,-0.74) circle (4.7pt);
  \node[font=\footnotesize, text=white, inner sep=0pt, anchor=base] at (25.83,-2.84) {$b$};
  \filldraw[fill=black, draw=black] (51.96,-30.00) circle (4.7pt);
  \node[font=\footnotesize, text=white, inner sep=0pt, anchor=base] at (51.96,-32.10) {$c$};
  \filldraw[fill=black, draw=black] (-21.88,-2.65) circle (4.7pt);
  \node[font=\footnotesize, text=white, inner sep=0pt, anchor=base] at (-21.88,-4.75) {$d$};
  \filldraw[fill=black, draw=black] (-6.16,32.63) circle (4.7pt);
  \node[font=\footnotesize, text=white, inner sep=0pt, anchor=base] at (-6.16,30.53) {$e$};
  \filldraw[fill=black, draw=black] (-51.96,-30.00) circle (4.7pt);
  \node[font=\footnotesize, text=white, inner sep=0pt, anchor=base] at (-51.96,-32.10) {$f$};
  \filldraw[fill=black, draw=black] (6.99,-21.71) circle (4.7pt);
  \node[font=\footnotesize, text=white, inner sep=0pt, anchor=base] at (6.99,-23.81) {$g$};
  \filldraw[fill=white, draw=black] (12.49,9.31) circle (4.7pt);
  \node[font=\footnotesize, text=black, inner sep=0pt, anchor=base] at (12.49,7.21) {$h$};
  \filldraw[fill=white, draw=black] (27.86,-16.96) circle (4.7pt);
  \node[font=\footnotesize, text=black, inner sep=0pt, anchor=base] at (27.86,-19.07) {$i$};
  \filldraw[fill=white, draw=black] (-8.23,6.02) circle (4.7pt);
  \node[font=\footnotesize, text=black, inner sep=0pt, anchor=base] at (-8.23,3.92) {$j$};
  \filldraw[fill=white, draw=black] (-26.08,-18.23) circle (4.7pt);
  \node[font=\footnotesize, text=black, inner sep=0pt, anchor=base] at (-26.08,-20.33) {$k$};
\end{tikzpicture}\\
(d) \ex{AT10} & (e) \ex{ATS11}
\end{tabular}
\caption{The polyhedral graphs of the five polyhedra. The vertices of $N$, whose curvature is made negative, are drawn in black. The vertices are labeled as in \tablename~\ref{tab:coords}.}
\label{fig:exgraphs}
\end{figure}
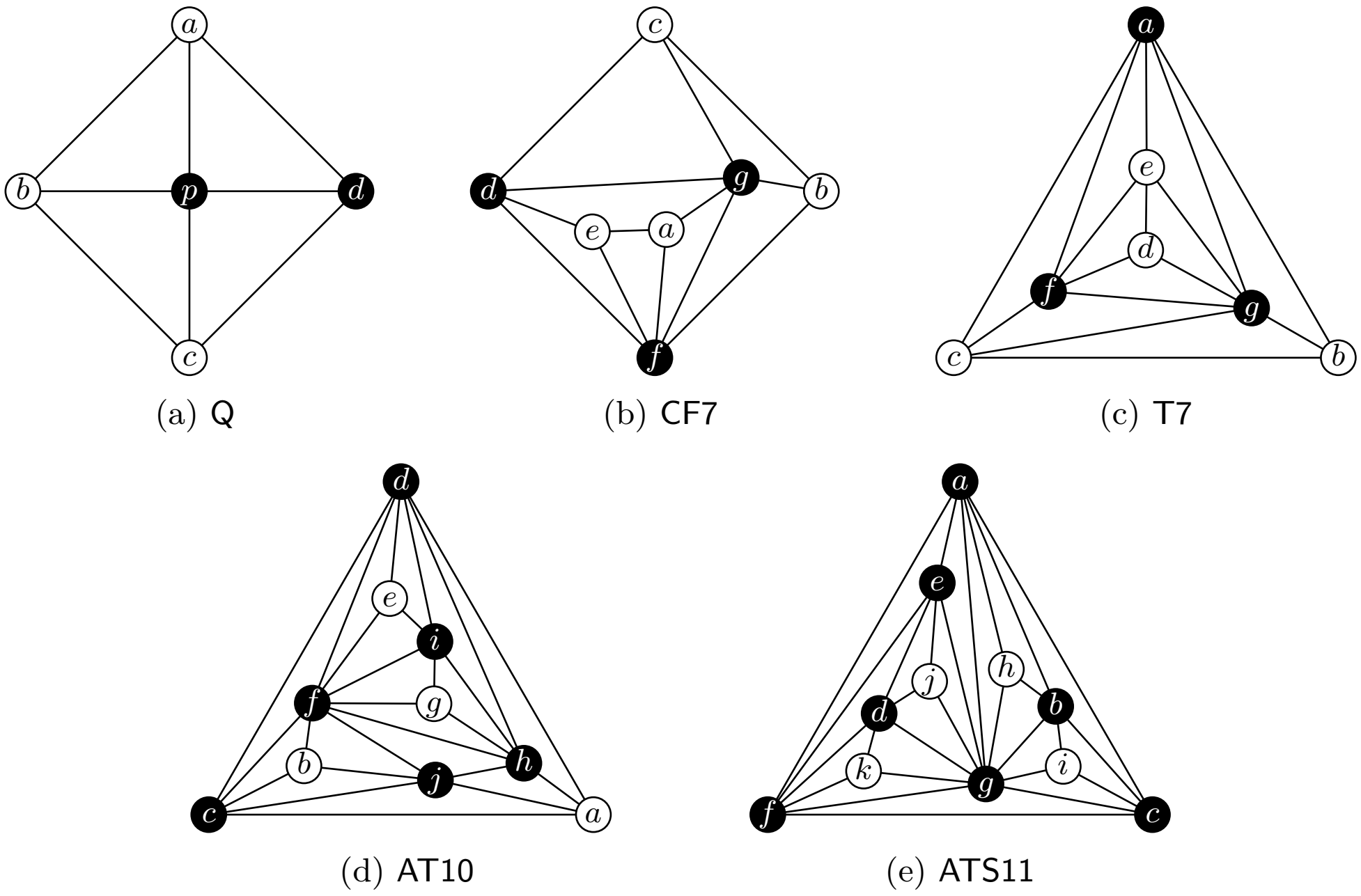

\medskip
We applied Algorithm~\ref{alg:search} to the graph $G$ of the quadrangular pyramid, one of the polyhedral graphs with 5 vertices (see \figurename~\ref{fig:graphs}), with $N = \{d, p\}$, and obtained the coordinates of \ex{Q} (see \figurename~\ref{fig:exgraphs}~(a)).
The polyhedron \ex{Q} has 5 vertices and 5 faces, and every edge unfolding of it overlaps, as we show in Section~\ref{sec:overlap}.
Hence Corollary~\ref{cor:lower} gives the following theorem.

\begin{theorem}
\label{thm:Qmin}
The polyhedron \ex{Q} has the fewest vertices and, at the same time, the fewest faces among all ununfoldable polyhedra.
\end{theorem}

Similarly, we obtained the coordinates of \ex{CF7}, \ex{T7}, \ex{AT10}, and \ex{ATS11} by applying Algorithm~\ref{alg:search} to the polyhedral graphs and the sets $N$ shown in \figurename~\ref{fig:exgraphs}~(b)--(e).
Here, both when choosing and when moving the coordinates, we also required all the faces to be convex for \ex{CF7}, all the faces to be acute triangles for \ex{AT10}, and, for \ex{ATS11}, all the faces to be acute triangles and the polyhedron to be stacked.
\tablename~\ref{tab:coords} shows the obtained coordinates rounded to integers.

\begin{table}[tb]
\caption{The vertex coordinates of the five polyhedra.}
\label{tab:coords}
\centering
\setlength{\tabcolsep}{4pt}%
\begin{tabular}{@{}crrr@{\hspace{4mm}}crrr@{\hspace{4mm}}crrr@{\hspace{4mm}}crrr@{\hspace{4mm}}crrr@{}}
\toprule
\multicolumn{4}{c}{\ex{Q}} & \multicolumn{4}{c}{\ex{CF7}} & \multicolumn{4}{c}{\ex{T7}} & \multicolumn{4}{c}{\ex{AT10}} & \multicolumn{4}{c}{\ex{ATS11}} \\
\cmidrule(lr){1-4} \cmidrule(lr){5-8} \cmidrule(lr){9-12} \cmidrule(lr){13-16} \cmidrule(lr){17-20}
 & $x$ & $y$ & $z$ &  & $x$ & $y$ & $z$ &  & $x$ & $y$ & $z$ &  & $x$ & $y$ & $z$ &  & $x$ & $y$ & $z$ \\
\midrule
$a$ & $7$ & $4$ & $0$ & $a$ & $4$ & $-3$ & $0$ & $a$ & $0$ & $-1$ & $1$ & $a$ & $82$ & $-11$ & $-4$ & $a$ & $6$ & $-2$ & $2$ \\
$b$ & $-6$ & $-3$ & $0$ & $b$ & $2$ & $-4$ & $-3$ & $b$ & $-2$ & $-2$ & $2$ & $b$ & $10$ & $-36$ & $80$ & $b$ & $4$ & $2$ & $4$ \\
$c$ & $3$ & $1$ & $0$ & $c$ & $-3$ & $6$ & $2$ & $c$ & $5$ & $0$ & $-2$ & $c$ & $11$ & $-59$ & $-5$ & $c$ & $3$ & $-2$ & $4$ \\
$d$ & $0$ & $0$ & $0$ & $d$ & $-1$ & $1$ & $0$ & $d$ & $-2$ & $5$ & $-6$ & $d$ & $0$ & $-41$ & $-20$ & $d$ & $1$ & $-6$ & $1$ \\
$p$ & $3$ & $2$ & $1$ & $e$ & $-3$ & $-1$ & $0$ & $e$ & $0$ & $-4$ & $6$ & $e$ & $-56$ & $151$ & $-39$ & $e$ & $4$ & $-3$ & $-1$ \\
 & & &  & $f$ & $0$ & $-1$ & $-1$ & $f$ & $0$ & $1$ & $-1$ & $f$ & $-3$ & $-40$ & $-8$ & $f$ & $3$ & $-3$ & $2$ \\
 & & &  & $g$ & $0$ & $1$ & $0$ & $g$ & $-1$ & $0$ & $0$ & $g$ & $-64$ & $158$ & $8$ & $g$ & $1$ & $0$ & $1$ \\
 & & &  &  & & &  &  & & &  & $h$ & $0$ & $-40$ & $4$ & $h$ & $13$ & $18$ & $-20$ \\
 & & &  &  & & &  &  & & &  & $i$ & $16$ & $-34$ & $-8$ & $i$ & $-12$ & $2$ & $13$ \\
 & & &  &  & & &  &  & & &  & $j$ & $5$ & $-50$ & $-7$ & $j$ & $-14$ & $-3$ & $-26$ \\
 & & &  &  & & &  &  & & &  &  & & &  & $k$ & $-9$ & $-3$ & $21$ \\
\bottomrule
\end{tabular}

\end{table}

\section{Verification that every edge unfolding overlaps}
\label{sec:overlap}

Herein, we present the results of applying the method of Section~\ref{subsec:counting} to the five polyhedra with the coordinates in \tablename~\ref{tab:coords}.
To enumerate the MOPUs, we used rotational unfolding~\cite{SS24}, and decided whether the two end faces overlap by the interval arithmetic described in Section~\ref{subsec:rotational}.
We used the TdZdd library\footnote{\url{https://github.com/kunisura/TdZdd}} to construct the ZDDs and to apply the subsetting technique.
All computational experiments were conducted on a Mac Studio with an Apple M3 Ultra chip and 256 GB of memory, running macOS 15.3.\footnote{The source code and the coordinates of each polyhedron are available at \url{https://doi.org/10.5281/zenodo.24837762}.}
\tablename~\ref{tab:results} shows the results.
For each of the five polyhedra, the number of non-overlapping edge unfoldings is zero.

\begin{table}[tb]
\caption{The numbers of edge unfoldings, MOPUs, and non-overlapping edge unfoldings of the five polyhedra.}
\label{tab:results}
\centering
\begin{tabular}{@{}lrrr@{}}
\toprule
Polyhedron & Edge unfoldings & MOPUs & \begin{tabular}[b]{@{}r@{}}Non-overlapping\\edge unfoldings\end{tabular} \\
\midrule
\ex{Q} & $45$ & $45$ & $0$ \\
\ex{CF7} & $585$ & $259$ & $0$ \\
\ex{T7} & $1{,}488$ & $477$ & $0$ \\
\ex{AT10} & $131{,}976$ & $4{,}601$ & $0$ \\
\ex{ATS11} & $495{,}360$ & $7{,}824$ & $0$ \\
\bottomrule
\end{tabular}
\end{table}

Note that we also verified, by exact computation with rational numbers, that the coordinates in \tablename~\ref{tab:coords} give polyhedra with the polyhedral graphs in \figurename~\ref{fig:exgraphs} (every face is flat, and the faces intersect only at the edges and vertices they share).
We verified, also by exact computation, that all the faces of \ex{CF7} are convex, that all the faces of \ex{AT10} and \ex{ATS11} are acute triangles, and that \ex{ATS11} is stacked.
Thus the following theorem holds.

\begin{theorem}
\label{thm:main}
Each of \ex{Q}, \ex{CF7}, \ex{T7}, \ex{AT10}, and \ex{ATS11} is a topologically convex polyhedron all of whose edge unfoldings overlap.
\end{theorem}

\section{Conclusion}
\label{sec:conclusion}

We have refuted Conjecture~\ref{conj:ADE} by giving the ununfoldable polyhedron \ex{Q} with 5 vertices and 5 faces.
Moreover, we have shown that \ex{Q} has the fewest vertices and, at the same time, the fewest faces among all ununfoldable polyhedra.
We have also given the ununfoldable polyhedra \ex{CF7}, \ex{T7}, and \ex{AT10}, which have fewer vertices and fewer faces than the known examples for the cases where all the faces are convex, all are triangles, and all are acute triangles, respectively.
In addition, we have given the ununfoldable polyhedron \ex{ATS11}, which has fewer vertices and fewer faces than the known example for the case where all the faces are acute triangles and the polyhedron is stacked.
We found them by first fixing the vertices whose curvature is made negative, then reducing the number of edge unfoldings to be examined by Lemmas~\ref{lem:negative} and~\ref{lem:local}, and finally searching for the vertex coordinates by computer.
We then rounded the obtained coordinates to integers and rigorously verified that every edge unfolding overlaps, using rotational unfolding with interval arithmetic and ZDD-based counting.

A natural next step is to determine whether \ex{CF7}, \ex{T7}, \ex{AT10}, and \ex{ATS11} have the fewest vertices or the fewest faces among the ununfoldable polyhedra satisfying the respective conditions.
In particular, if all the faces of a polyhedron are triangles, then so are all the faces of its polyhedral graph, and the number of faces is determined by the number of vertices.
Hence the only candidates with fewer vertices or fewer faces than \ex{T7} are, among the graphs in \figurename~\ref{fig:graphs}, the triangular bipyramid with 5 vertices and the two polyhedral graphs with 6 vertices whose faces are all triangles.
For these polyhedral graphs, one may either show that a non-overlapping edge unfolding exists whatever the coordinates are, or search for coordinates for which every edge unfolding overlaps.

\bibliography{myref}

\end{document}